\documentclass[a4paper,fleqn]{cas-dc}

\usepackage[numbers]{natbib}
\usepackage{algorithm}
\usepackage{algpseudocode}
\usepackage{float}
\usepackage{graphicx}
\usepackage{subcaption}
\usepackage{amsopn}
\usepackage{algorithmicx}
\usepackage{balance}

\algnewcommand\algorithmicswitch{\textbf{switch}}
\algnewcommand\algorithmiccase{\textbf{case}}
\algnewcommand\algorithmicassert{\texttt{assert}}
\algnewcommand\Assert[1]{\State \algorithmicassert(#1)}%
\algdef{SE}[SWITCH]{Switch}{EndSwitch}[1]{\algorithmicswitch\ #1\ \algorithmicdo}{\algorithmicend\ \algorithmicswitch}%
\algdef{SE}[CASE]{Case}{EndCase}[1]{\algorithmiccase\ #1}{\algorithmicend\ \algorithmiccase}%
\algtext*{EndSwitch}%
\algtext*{EndCase}%
\floatname{algorithm}{Pseudo-code}

\begin{document}
    \let\WriteBookmarks\relax
    \def\floatpagepagefraction{1}
    \def\textpagefraction{.001}
    \shorttitle{Scalable Environment for Parallel Population-Based Optimization}
    \shortauthors{B. Bošković et~al.}

    \title [mode = title]{Scalable Environment for Parallel Population-Based Optimization}
    \tnotemark[1,2]

    \tnotetext[1]{The authors acknowledge the financial support from the Slovenian
    Research and Innovation Agency (Research Core Funding No. P2-0041
    – Computer Systems, Methodologies, and Intelligent Services).}

    \tnotetext[2]{The authors gratefully acknowledge the HPC RIVR consortium
        (\href{https://www.hpc-rivr.si}{www.hpc-rivr.si}) and EuroHPC JU
        (\href{https://eurohpc-ju.europa.eu/}{eurohpc-ju.europa.eu}) for funding this research by providing
        computing resources of the HPC system VEGA at the Institute of Information Science
        (\href{https://www.izum.si/en/home/}{www.izum.si}).}

    \author[]{Borko Bošković}[orcid=0000-0002-7595-2845]
    \cormark[1]
    \ead{borko.boskovic@um.si}
    \credit{Conceptualization of this study, Methodology, Investigation, Data curation,
    Software, Writing – original draft, Writing – review and editing}

    \author[]{Blaž Pšeničnik}[orcid=0009-0000-1598-8056]
    \ead{blaz.psenicnik1@um.si}
    \credit{Software, Investigation, Data curation, Writing – review and editing}

    \author[]{Jan Popič}[orcid=0000-0002-7156-7050]
    \ead{jan.popic1@um.si}
    \credit{Software, Investigation, Data curation, Writing – review and editing}

    \author[]{Aljaž Brest}[orcid=0009-0008-7830-2304]
    \ead{aljaz.brest1@um.si}
    \credit{Writing – review and editing, Validation}
    
    \author[]{Janez Brest}[orcid=0000-0001-5864-3533]
    \ead{janez.brest@um.si}
    \credit{Software, Writing – review and editing, Validation}

    \affiliation[]{organization={University of Maribor,
    Faculty of Electrical Engineering and Computer Science},
        addressline={Koroška cesta 46},
        city={Maribor},
        postcode={2000},
        country={Slovenia}}

    \cortext[1]{Corresponding author} 

    \nonumnote{The source code of the stochastic solvers environment is available at:
    \url{https://github.com/UM-LABRAJ/ssce}}
    \nonumnote{The experimental data are available at:
    \url{https://zenodo.org/records/25092090}}

    \begin{abstract}
    We present a scalable programming environment for parallel population-based single-objective
    optimization. The environment enables developers to transform sequential solvers into parallel
    implementations with minimal code modifications or develop new parallel solvers from scratch. It
    combines coarse-grained parallelism across CPU threads and distributed processes with
    fine-grained GPU acceleration for asynchronous evaluation of candidate solutions. The population
    is partitioned into subpopulations, further divided into smaller chunks. Each subpopulation is
    assigned to a CPU thread that generates candidate solutions and submits them to the GPU for
    asynchronous evaluation in chunks. For distributed execution, the environment supports
    exchanging information about the best solutions across computing nodes. It also enables
    independent optimization runs to execute in parallel, facilitating algorithm evaluation and
    development. The environment is evaluated using differential evolution and its variants, jDE and
    L-SHADE, on the Weierstrass function and the CEC'17 and CEC'13 LSGO benchmark suites.
    Experimental results show that parallel execution substantially increases evaluation throughput
    while reducing runtime and energy consumption, thereby improving optimization performance. The
    best hybrid CPU--GPU configuration achieved a speedup of 685.4$\times$ with four GPUs and
    reduced energy consumption by 99.7\% with two GPUs, relative to single-threaded CPU execution.
    Compared with EvoX and EvoTorch, the environment demonstrates promising scalability in
    CPU-thread-based execution and competitive performance in GPU-accelerated optimization.
    \end{abstract}


    \maketitle

    \section{Introduction}
    \label{sec:introduction}

    Stochastic population-based algorithms for single-ob\-jective optimization are widely used to
    solve complex optimization problems across various domains and therefore represent a
    general-purpose optimization approach. Such algorithms formulate optimization as a search
    process in the solution space, where a population of candidate solutions evolves iteratively
    toward an optimal solution. The primary objective is to identify the optimal solution within the
    specified bound constraints, as expressed in Eq.~(\ref{eq:opt}), where $f(\mathbf{x})$ denotes
    the objective function representing the optimization problem, $\mathbf{x}$ is a candidate
    solution, $\mathbf{x}^{*}$ is the optimal solution, $D$ is the dimensionality of the problem,
    and $S$ is the feasible solution space defined by the lower ($\mathbf{l}$) and upper
    ($\mathbf{u}$) bounds.

    \begin{equation}
        {\mathbf{x}^{*} = \arg\min_{\mathbf{x} \in S} f(\mathbf{x})}; ~~~ S =
        \{\mathbf{x} \in \mathbb{R}^{D} \mid \mathbf{l} \le \mathbf{x} \le \mathbf{u}\}
        \label{eq:opt}
    \end{equation}

    Parallel and distributed population-based optimization can significantly improve the efficiency
    and scalability of these algorithms, enabling researchers and practitioners to reduce
    optimization time and energy consumption while addressing larger and more complex optimization
    problems. Researchers in the field of stochastic optimization develop a wide range of
    population-based algorithms and evaluate them using standard benchmark
    problems~\citep{cec17,cec19,nikolaus21}. Algorithm performance is typically assessed using a
    platform-independent metric, namely the number of function evaluations (\textit{NFEs}). In the
    fixed-budget approach, \textit{NFEs} serves as a stopping criterion. Once a predefined budget of
    \textit{NFEs} is exhausted, the optimization process terminates and returns the best solution
    found. In the fixed-target approach, researchers measure the number of function evaluations
    required for an algorithm to achieve a predefined solution quality. Owing to this evaluation
    methodology, algorithms are often implemented as sequential prototype solvers in various
    programming languages, including interpreted languages. Although such solvers are suitable for
    assessing algorithmic performance, they cannot fully exploit the computational capabilities of
    modern hardware and are therefore unsuitable for solving demanding real-world optimization
    problems. To overcome this limitation, we designed a programming environment that enables the
    simple and efficient implementation of population-based solvers capable of exploiting modern
    computing hardware. In real-world optimization scenarios, the runtime of an algorithm is a
    critical consideration. Therefore, in addition to the \textit{NFEs} metric, our environment uses
    runtime as a performance measure in fixed-target scenarios and as a stopping criterion in
    fixed-budget scenarios.

    We designed the Scalable Stochastic Computing Environment (SSCE) to be modular and extensible,
    allowing researchers to easily integrate population-based algorithms, optimization problems, and
    performance metrics. The central component of an optimization algorithm is the population, ${\bf
    P}=\{{\bf x}_1, {\bf x}_2, \ldots, {\bf x}_{N_p}\}$, which consists of $N_p$ candidate
    solutions ${\bf x}_i=(x_{i,1}, x_{i,2}, \ldots, x_{i,D})$ that evolve throughout the
    optimization process. To improve computational efficiency, the computational model supports both
    coarse-grained and fine-grained parallelism. Coarse-grained parallelism enables multiple threads
    to execute algorithmic operations concurrently, whereas fine-grained parallelism accelerates
    population evaluation on GPUs. Since population evaluation is often the most computationally
    intensive component of the optimization process, parallel evaluation can substantially increase
    the number of solution evaluations performed per second and thereby reduce the overall
    optimization time. To maximize GPU utilization, the environment employs asynchronous population
    evaluation, allowing algorithm execution to proceed while population data are transferred to and
    evaluated on the GPU. This minimizes idle time and improves resource utilization. For
    distributed computing, the environment supports the exchange of information about the best
    solutions found across multiple computing nodes, further enhancing the optimization process.
    This capability is particularly effective when different nodes employ complementary optimization
    strategies, with some focusing on exploration and others on exploitation. By using these
    mechanisms, the proposed environment reduces optimization time and energy consumption under the
    fixed-target approach, improves solution quality within a fixed-budget approach, and enables
    researchers to tackle larger, more computationally intensive, and more complex optimization
    problems.

    Parallel and distributed execution can also significantly reduce the time required to evaluate
    performance of an algorithm on a given optimization problem or benchmark suite. This enables
    researchers to assess their algorithms more efficiently across a wide range of optimization
    problems using both hardware-independent and hardware-dependent performance metrics. Multiple
    independent runs are particularly important for the statistical analysis of stochastic
    optimization algorithms. In the proposed programming model, algorithm developers do not need to
    consider the details of the benchmarking process. Instead, these responsibilities are delegated
    to benchmark developers, who can implement optimization problems, define performance metrics,
    and specify all benchmarking parameters. This separation of concerns allows algorithm developers
    to focus on algorithm design while ensuring a consistent, efficient, and fair evaluation
    process. As a result, algorithms can be evaluated, compared, and analyzed quickly and
    systematically.

    To facilitate the development of computationally efficient solvers, our programming model
    provides a simple and intuitive interface that allows developers to transform sequential solvers
    into parallel and distributed implementations with minimal code modifications. The proposed
    model enables developers to focus on the algorithmic aspects of their solvers without needing to
    manage the complexities of parallel and distributed computing. In addition, the proposed
    environment offers a powerful command-line interface that allows users to configure and execute
    optimization processes. Users can specify a wide range of parameters to tailor the optimization
    process to their requirements. Consequently, the proposed environment serves not only as a
    powerful tool for researchers developing and evaluating optimization algorithms but also as a
    practical environment for end users seeking to solve real-world optimization problems. Through
    its simple and intuitive programming model, efficient computational model, powerful benchmarking
    mechanism, and flexible command-line interface, the environment aims to accelerate the
    development of novel optimization algorithms and facilitate their application to real-world
    optimization problems. To demonstrate these capabilities, we implemented and evaluated several
    well-known population-based optimization algorithms and compared their performance with that of
    their sequential counterparts. The experimental results show that substantial speedups, energy
    savings, and improved solution quality can be achieved through both coarse-grained and
    fine-grained parallelization with only minimal code modifications.

    Based on the discussion above, the primary goal of this research is to fully exploit the
    computational capabilities of modern hardware to accelerate population-based stochastic
    optimization. To achieve this goal, the following research objectives were defined:
    \begin{itemize}
        \item Develop a scalable computational model for parallel and distributed population-based
        single-objective optimization on heterogeneous computing platforms.
        \item Design a programming model that simplifies the development of efficient parallel and
        distributed solvers.
        \item Provide coarse-grained parallelism through the parallel execution of optimization runs
        across multiple CPU threads and distributed processes.
        \item Provide fine-grained parallelism through GPU acceleration and the asynchronous
        evaluation of population members.
    \end{itemize}

    The proposed environment was implemented in C++, a language that provides powerful abstractions
    while enabling the development of highly efficient optimization solvers. CPU-based
    parallelization was realized using C++ threads, GPU-based acceleration was implemented through
    the CUDA (Compute Unified Device Architecture) framework, and distributed execution was
    supported via the Open MPI framework.

    The remainder of this paper is organized as follows. Section~\ref{sec:related} reviews related
    work on parallel and distributed population-based stochastic optimization. In
    Section~\ref{sec:models}, we present the proposed programming and computational model.
    Experimental results are reported in Section~\ref{sec:experimental-results}, where we evaluate
    the performance of the implemented algorithms and compare them with both their sequential
    counterparts and related optimization environments. Finally, Section~\ref{sec:conclusion}
    concludes the paper and outlines directions for future research.

    \section{Related work}
    \label{sec:related}
    The use of parallel and distributed computing to accelerate population-based optimization has
    been an active research topic for many years. For example, to reduce the computational cost
    associated with high-dimensional optimization problems, \citet{wang13} proposed a GPU-based
    parallel differential evolution algorithm that achieved speedups of up to 75 times compared
    with its sequential counterpart. A comprehensive overview of the design and implementation
    of parallel multi-objective evolutionary algorithms is provided in \citet{Talbi19}. In
    \citet{Casella18}, GPU- and multi-core-based differential evolution was applied to range
    image registration, while \citet{Ha22} introduced a CUDA-based parallel differential
    evolution algorithm with a cooperative multi-search strategy for truss sizing optimization.
    Furthermore, distributed differential evolution has emerged as an effective paradigm in which
    multiple populations cooperate to solve complex optimization problems efficiently~\citep{Li23}.

    The success of parallelization in addressing computationally demanding optimization problems has
    also stimulated the development of specialized frameworks and software environments. Numerous
    environments for stochastic population-based optimization have been developed in various
    programming languages. Examples of Java-based frameworks include ECJ~\citep{scott19},
    JECDM~\citep{tomczyk25}, and MOEA~\citep{Zatarain25}. Likewise, several Python-based
    environments have been proposed, including SciPy~\citep{virtanen20}, Pymoo~\citep{blank20},
    Pymoode~\citep{bruno23}, EvoTorch~\citep{toklu23}, and EvoX~\citep{huang25}. C++ implementations
    include Sferesv2~\citep{mouret10}, Paradiseo~\citep{Dreo21}, OptFrame~\citep{coelho11,coelho20},
    Pag\-mo~\citep{biscani20}, and ECF~\citep{jakobovic24}. Most of these environments support both
    single- and multi-objective optimization and provide mechanisms for parallel execution. Some
    environments also support distributed execution and GPU-based acceleration. Among these
    frameworks, EvoTorch and EvoX are the most closely related to the proposed environment. EvoTorch
    supports optimization on both CPUs and GPUs and additionally provides support for distributed
    execution. EvoX focuses on distributed and heterogeneous execution of evolutionary algorithms
    and employs a computational model specifically optimized for large-scale GPU-based computation.
    As a result, both EvoTorch and EvoX, which are tightly integrated with the PyTorch tensor
    library, are well suited for solving large-scale optimization problems.

    The proposed environment supports both coarse-grained and fine-grained parallelism.
    Coarse-grained parallelism enables the execution of algorithmic logic across multiple CPU
    threads and distributed computing nodes, whereas fine-grained parallelism accelerates population
    evaluation on GPUs. In contrast to the aforementioned approaches, the proposed environment
    divides the population into subpopulations, each of which is assigned to a dedicated CPU thread.
    Each subpopulation is further partitioned into smaller chunks, which are submitted to the GPU
    for asynchronous evaluation. This asynchronous evaluation maximizes computational efficiency and
    resource utilization. In distributed environments, information about the best solutions found is
    exchanged among computational nodes, further improving optimization performance. Furthermore,
    the proposed environment does not limit developers to specific programming paradigms such as
    vectorization, allowing existing sequential solvers to be transformed into parallel and
    distributed solvers with minimal code modifications. We demonstrate this capability using
    mechanisms employed in selected differential evolution (DE) algorithms, such as unique
    individual selection and adaptive population size reduction, which cannot be implemented
    efficiently within vectorization-based frameworks.

    \section{Programming and Computational Model}
    \label{sec:models}
    In this work, we introduce parallelization at both the algorithm and run levels.
    Algorithm-level parallelization enables the concurrent execution of a single optimization run,
    whereas run-level parallelization allows multiple independent optimization runs to be executed
    concurrently.

    \subsection{Algorithm-level parallelization}
    \label{subsec:parallel-algorithm}

        \vspace{0pt}
        \begin{algorithm}[t]
        \scriptsize
        \caption{The DE algorithm}
        \begin{algorithmic}[1]
            \Statex
                \Function{de::de}{~}
                : \textcolor{blue}{\Call{algorithm}{"DE","Differential Evolution"}}
                \State  {\it Np} = 100, {\it F} = 0.5, {\it Cr} = 0.9
                \State \textcolor{blue}{\Call{add\_info}{"Paper", "R. Storn and K. Price, Differential ..."}}
                \EndFunction
            \Statex
            \Function{de::register\_options}{Options \& $options$}
                \State \textcolor{blue}{algorithm::\Call{register\_options}{options};}
                \State \textcolor{blue}{\Call{add\_option}{$options$, "Np", "Population size", {\it Np}, "100"}}
                \State \textcolor{blue}{\Call{add\_option}{$options$, "F", "Mutation scale factor", {\it F}, "0.5"}}
                \State \textcolor{blue}{\Call{add\_option}{$options$, "Cr", "Crossover probability", {\it Cr}, "0.9"}}
            \EndFunction
            \Statex
            \Function{de::init}{~}
                \State \textcolor{blue}{\Call{initialization}{{\it Np}}}
                \State \textcolor{blue}{$current$.\Call{init}{{\it Np}, {\it D}, {\it C}, {\it T}}}
                \State \textcolor{blue}{$trial$.\Call{init}{{\it Np}, {\it D}, {\it C}, {\it T}}}
            \EndFunction
            \Statex
            \Function{de::rand1bin}{$current$, $trial$, $rng$, $tid$}
                \For{[$start$, $end$] = \textcolor{blue}{current.\Call{get\_chunks}{$tid$}}}
                    \For{$i = start$ \textbf{to} $end$}
                        \State \textbf{do} $ i_1 =$ \Call{uniform\_dist$_{\text{Np}}$}{$rng$} \textbf{while} $i_1 = i $
                        \State \textbf{do} $ i_2 =$ \Call{uniform\_dist$_{\text{Np}}$}{$rng$} \textbf{while} $i_2 \in \{i, i_1\} $
                        \State \textbf{do} $ i_3 =$ \Call{uniform\_dist$_{\text{Np}}$}{$rng$} \textbf{while} $i_3 \in \{i, i_1, i_2\}$
                        \State $j_{rand} $ = \Call{uniform\_dist$_\text{D}$}{$rng$}
                        \For{$j = 0$ \textbf{to} $D-1$}
                            \If{\Call{rand$_{01}$}{$rng$} $< \mathit{Cr}$ \textbf{or} $j_{rand} = j$}
                                \State $trial_{i,j} = current_{i_1,j} + F \cdot (current_{i_2,j} - current_{i_3,j})$
                            \Else
                                \State $trial_{i,j} = current_{i,j}$
                            \EndIf
                        \EndFor
                    \EndFor
                    \State \textcolor{blue}{\Call{async\_eval}{$trial$, $start$, $end$, $tid$}}
                \EndFor
                \State \textcolor{blue}{\Call{sync\_eval}{$trial$, $tid$}}
            \EndFunction
            \Statex
            \Function{de::selection}{$current$, $trial$, $tid$}
                \For{[$start$, $end$] = \textcolor{blue}{current.\Call{get\_chunks}{$tid$}}}
                    \For{$i = start$ \textbf{to} $end$}
                        \If{$trial_{i}.obj\_value \le current_{i}.obj\_value$}
                            \State $current_{i} = trial_{i}$
                        \EndIf
                    \EndFor
                \EndFor
            \EndFunction
            \Statex
            \Function{de::main}{$rng$, $tid$}
                \State \textcolor{blue}{\Call{first\_population}{$current$, $rng$, $tid$}}
                \While{ \textcolor{blue}{\Call{next\_iteration}{~} }}
                    \State \Call{rand1bin}{$current$, $trial$, $rng$, $tid$}
                    \State \Call{selection}{$current$, $trial$, $tid$}
                \EndWhile
            \EndFunction
        \end{algorithmic}
        \label{code::de}
        \end{algorithm}
    \hfill
        \vspace{0pt}
        \begin{algorithm}[t]
        \scriptsize
        \caption{The Sphere problem}
        \begin{algorithmic}[1]
            \Statex
            \Function{sphere::sphere}{~}
                \State \textcolor{blue}{\Call{problem}{"Sphere", "Sphere function"}}
            \EndFunction
            \Statex
            \Function{sphere::init}{~}
                \State \textcolor{blue}{\Call{problem::init}{~}}
                \State \textcolor{blue}{\Call{set\_bkt\_obj\_value}{0}}
                \State \textcolor{blue}{\Call{set\_min}{vector(D, -100.0)}}
                \State \textcolor{blue}{\Call{set\_max}{vector(D, 100.0)}}
            \EndFunction
            \Statex
            \Function{sphere::cpu\_eval}{{\it x}}
                \State {\it sum} = 0
                \For{$j = 0$ \textbf{to} $D-1$}
                    \State {\it sum} $ += x_j * x_j $
                \EndFor
                \State \textbf{return} {\it sum}
            \EndFunction
            \Statex
            \Function{sphere::cuda\_eval}{{\it x}, {\it f}, {\it n}, {\it D}}
                \State $\mathit{threads} = 32$
                \While {$\mathit{threads} < D$ \textbf{and} $\mathit{threads} < 256$}
                    \State $\mathit{threads} = \mathit{threads} * 2$
                \EndWhile
                \State $\mathit{shared} = ((\mathit{threads} + 31) / 32) * \textbf{sizeof(double)}$
                \State
                \Call{cuda\_evaluate\_block$\textrm{<<}n,threads,shared\textrm{>>}$}{{\it x}, {\it f}, {\it D}}
            \EndFunction
            \Statex
            \Function{{\bf kernel} sphere::cuda\_evaluate\_block}{{\it x}, {\it f}, {\it D}}
                \State $\mathit {solution} = x + \textit{blockIdx} * D$;
                \State {\it sum} = 0
                \For{$j =  \textit{threadIdx}$ \textbf{to} $D-1$ \textbf{~:~}
                    $j \textit{~+=~} \textit{blockDim}$}
                    \State {\it sum} $ += \mathit{solution}_j * \mathit{solution}_j $
                \EndFor
                \State \Call{reduction\_sum}{$\mathit{sum}, \mathit{shared\_data}$}
                \State $f_{\textit{blockIdx}} = sum$
            \EndFunction
        \end{algorithmic}
        \label{code::sphere}
        \end{algorithm}

    The proposed algorithm-level parallelization model was designed to facilitate the implementation
    of a wide range of population-based stochastic optimization algorithms capable of exploiting
    parallel and distributed computing resources. It supports parallel execution on CPUs through C++
    threads, GPU acceleration using the CUDA framework, and distributed execution based on the MPI
    (Message Passing Interface) framework. To illustrate the proposed programming model, we use the
    DE algorithm and the Sphere problem as representative examples. DE is a well-established
    population-based optimization algorithm whose advanced variants have achieved state-of-the-art
    performance on several CEC (Congress on Evolutionary Computation) benchmark suites. The Sphere
    problem is a widely used benchmark function for evaluating optimization algorithms. Within the
    proposed model, the DE algorithm and the Sphere problem are implemented as shown in
    Pseudo-codes~\ref{code::de} and~\ref{code::sphere}, respectively. The functions highlighted in
    blue constitute the core application programming interface and provide the fundamental
    functionality of the proposed model.

    The DE algorithm inherits from \texttt{Algorithm}, which provides the base functionality for
    real-parameter bound-con\-strained optimization. Its constructor defines the algorithm name, a
    short description, default values of the control parameters, and a reference to the
    corresponding scientific publication. The \texttt{REGISTER\_OPTIONS} function registers
    command-line parameters, whereas the \texttt{INIT} function initializes all data structures
    required for optimization. Population allocation is performed through the
    \texttt{INITIALIZATION} function, where the maximum population size is specified. In addition,
    two populations consisting of {\it Np} individuals of dimension {\it D} are allocated. The chunk
    size ({\it C}) and the number of threads ({\it T}) are further used by the population
    partitioning mechanism.

    The main optimization logic is encapsulated within the \texttt{DE::MAIN} function, which is
    executed concurrently by all threads. Each thread is assigned a unique thread identifier ({\it
    tid}) and maintains its own random number generator ({\it rng}). This design ensures thread-safe
    random number generation without requiring synchronization, thereby improving computational
    efficiency. The thread identifier is provided for coordinating synchronization whenever
    necessary. Since multiple threads execute an optimization process, two populations,
    \textit{current} and \textit{trial}, are employed to avoid race conditions. The \textit{trial}
    population stores candidate solutions generated during the current iteration, whereas the
    \textit{current} population retains the existing solutions until the selection phase, during which
    superior trial solutions replace them. Combined with the partitioning mechanism, the use of
    separate populations ensures that multiple threads never modify the same solution concurrently.

    The partitioning mechanism divides the population into subpopulations and chunks. Each thread
    is assigned a dedicated subpopulation that is further partitioned into smaller chunks,
    as defined in Eq.~(\ref{eq:pop}). Here, ${\bf P}$ denotes the complete population, ${\bf P}_t$
    denotes the subpopulation assigned to thread $t$, and ${\bf P}_{t,c}$ denotes the $c$-th chunk
    of subpopulation ${\bf P}_t$. The total number of threads and chunks are denoted by $T$ and $C$,
    respectively.

    \begin{equation}
        {\bf P} = \bigcup_{t=0}^{T-1} {\bf P}_t,\qquad {\bf P}_t = \bigcup_{c=0}^{C-1} {\bf P}_{t,c}
        \label{eq:pop}
    \end{equation}

        \begin{figure*}[pos=t!]
        \centering
        \includegraphics[width=0.95\textwidth]{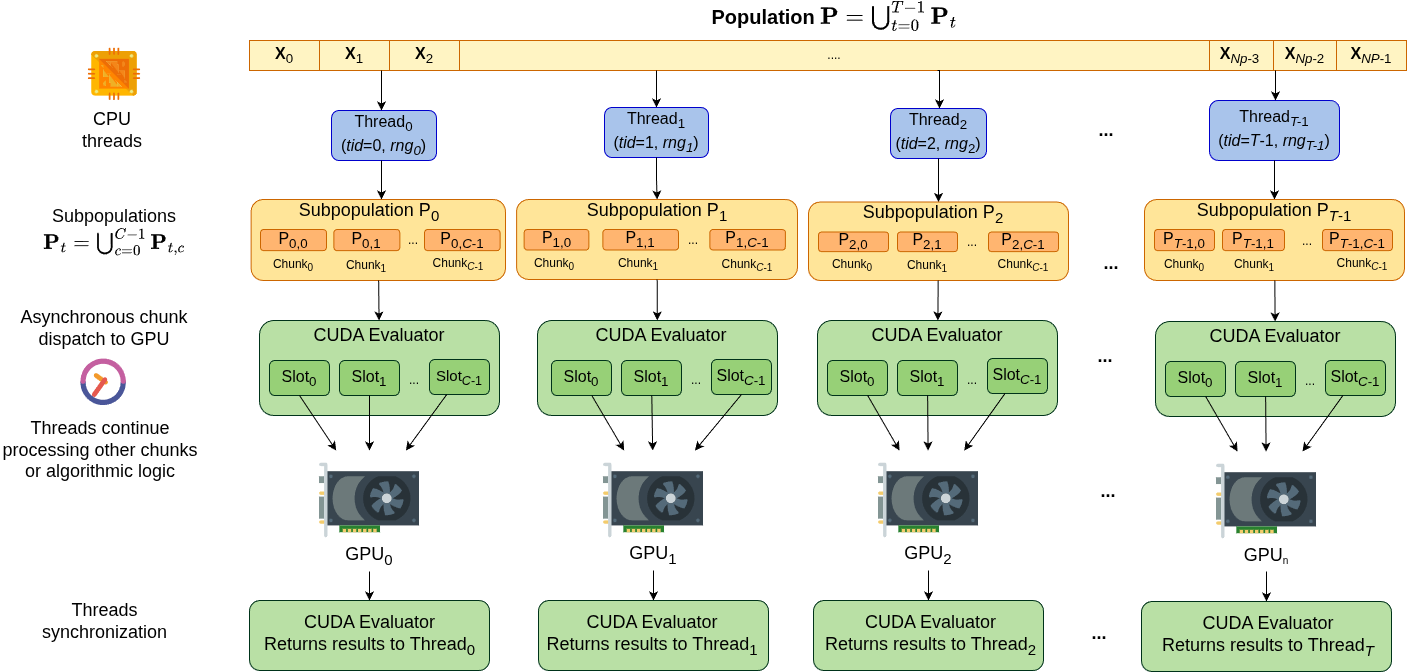}
        \caption{Population partitioning mechanism for parallel execution.}
        \label{fig:population_partitioning}
    \end{figure*}

    The \texttt{DE::MAIN} function does not explicitly perform candi\-date-solution evaluation as it
    is done in sequential solvers. Instead, evaluation is carried out asynchronously within the
    \texttt{DE::RAND1BIN} function. After a thread generates all trial vectors for an assigned
    chunk, asynchronous evaluation is initiated through the \texttt{ASYNC\_EVAL} function. Before
    finishing the \texttt{DE::RAND1BIN} function, all threads synchronize using the
    \texttt{SYNC\_EVAL} function, ensuring that the evaluation of the entire population has been
    completed. This approach overlaps population generation, data transfer, and GPU execution,
    thereby reducing idle time and maximizing hardware utilization. The described population
    partitioning and evaluation process is illustrated in Fig.~\ref{fig:population_partitioning}.
    Each thread processes solutions from its assigned chunks and submits them to a CUDA evaluator.
    The solutions are then transferred to GPUs and evaluated asynchronously. CUDA Graphs are
    employed to execute the complete evaluation pipeline, including solutions transfer to device,
    kernel execution, and the transfer of objective-function values back to the host. This approach
    reduces CPU and driver launch overhead, increases evaluation throughput, and integrates
    naturally with the asynchronous evaluation model.

    When GPUs are unavailable, candidate solutions are evaluated directly by CPU threads. In
    multi-GPU configurations, threads and their associated evaluation pipelines are assigned to
    devices in a round-robin manner. For example, with a population of 1280 individuals, 32
    threads, and two GPUs, each thread manages a subpopulation of $1280/32 = 40$ individuals, while
    16 threads are mapped to each GPU. With a chunk size of 20, each thread submits two chunks for
    evaluation, resulting in 32 chunks being processed by each GPU.
    
    At the end of the \texttt{DE::RAND1BIN} function, \texttt{SYNC\_EVAL} guarantees that all trial
    vectors have been evaluated and that the corresponding objective-function values have been
    transferred from the devices before the selection phase begins. Consequently, no additional
    synchronization is required before executing \texttt{DE::SELECTION}. Similarly, the
    \texttt{NEXT\_ITERATION} function acts as a synchronization barrier, ensuring that all threads
    have completed their assigned tasks before the next optimization iteration begins. 

\begin{figure*}[pos=t!]
        \centering
        \includegraphics[width=0.70\textwidth]{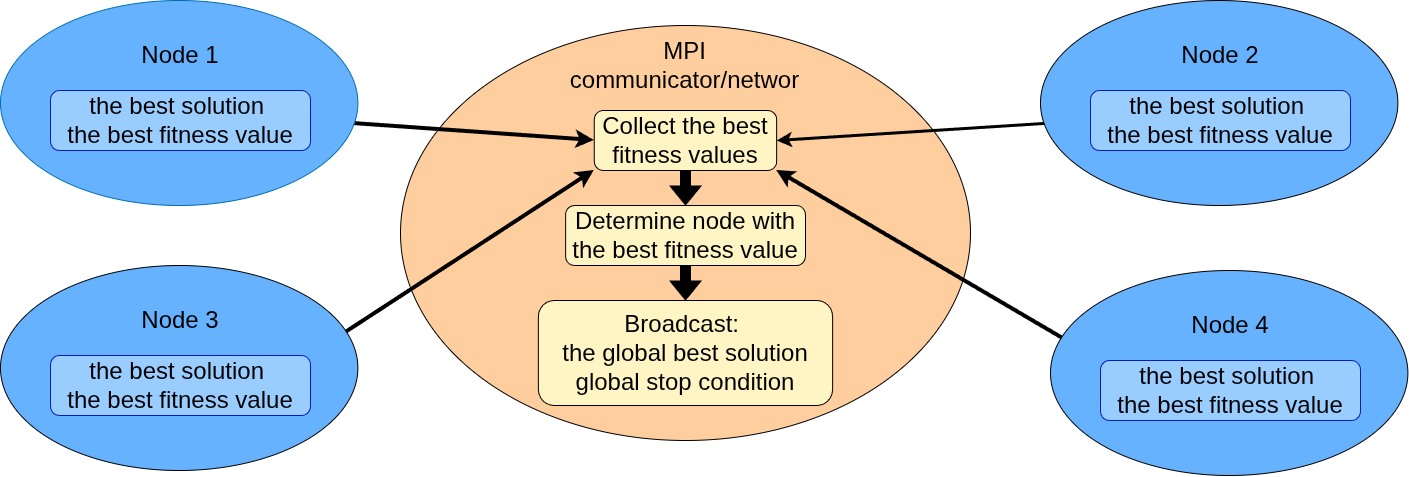}
        \caption{Exchange of best solutions in a distributed environment.}
        \label{fig:distributed_computing}
    \end{figure*}

    In a distributed environment, each computing node executes its own process with a predefined
    number of threads, and each thread independently executes the \texttt{DE::MAIN} function. This
    approach is particularly effective when different nodes employ complementary optimization
    strategies, with some emphasizing exploration and others exploitation. By exchanging information
    about the best solutions found across nodes, different optimization strategies can jointly
    contribute to both exploration and exploitation of the search space. Even when all nodes employ
    the same optimization strategy, information sharing can improve convergence and overall
    optimization efficiency. This mechanism (Fig.~\ref{fig:distributed_computing}) is integrated
    into the \texttt{SYNC\_EVAL} function. The global best solution is determined by comparing the
    best solutions obtained from all nodes and selecting the one with the best objective value. The
    corresponding solution and its objective value are then broadcast to all nodes. Local
    populations are updated by replacing the most similar individual with the global best solution
    whenever the latter is superior to the most similar individual. Consequently, the stopping
    conditions become dependent on the state of all participating nodes. The \texttt{SYNC\_EVAL}
    function therefore provides all information required by the \texttt{NEXT\_ITERATION} function to
    determine whether the optimization process should continue or terminate. The exchange of
    information about the best solution found is performed periodically according to a user-defined
    synchronization interval. More sophisticated distributed optimization mechanisms can also be
    incorporated; however, they typically require additional algorithm-specific logic. In contrast,
    the proposed approach is simple, fully integrated into the programming model, and does not
    require any additional algorithmic code.

    As discussed previously, the algorithmic logic is separated from the implementation of the
    optimization problem. Each problem must derive from the \texttt{Problem} class, as shown in
    Pseudo-code~\ref{code::sphere}.The constructor specifies the problem name and description,
    whereas the \texttt{INIT} function initializes all problem-specific data, including the lower
    and upper bounds of the search space and the best-known objective value, which can be used as a
    target objective value or an optimization stopping criterion. The \texttt{CPU\_EVAL} and
    \texttt{CUDA\_EVAL} functions implement objective-function evaluation for CPUs and GPUs,
    respectively. Within the \texttt{CUDA\_EVAL} function, the number of threads per block and the
    amount of shared memory are specified. The CUDA kernel (\texttt{CUDA\_EVALUATE\_BLOCK})
    evaluates $n$ candidate solutions using $n$ blocks, where each block is assigned to a single
    solution. The dimensions of a solution are distributed among all threads, and each thread
    computes a partial result for the solution assigned to that block. This is achieved using a loop
    in which the index is incremented by \texttt{blockDim}, corresponding to the number of threads
    in a block, until the problem dimension $D$ is reached. This mapping ensures that consecutive
    threads within a warp access consecutive elements of the solution vector, resulting in coalesced
    global-memory accesses. For the Sphere benchmark function, memory coalescing is particularly
    important because the computational workload per dimension is relatively low compared with the
    associated memory traffic. Each thread accumulates its partial result in a register
    (\texttt{sum}), whereas the final objective value is obtained through a parallel reduction using
    shared memory. The resulting objective value is subsequently stored in global memory
    ($f_{\textit{blockIdx}}$).

    This example illustrates the separation of responsibilities between problem and algorithm
    developers: the former are responsible for implementing solution evaluation, while the latter
    focus on the algorithmic logic. The proposed programming model abstracts the underlying
    parallelization mechanisms, including asynchronous evaluation, synchronization, and distributed
    execution. Within this computational model, CPUs handle algorithmic operations, population
    management, synchronization, and information exchange among distributed nodes, while GPUs are
    dedicated to asynchronous population evaluation.

    \subsection{Run-level parallelization}
    \label{subsec:parallel-runs}
    Because stochastic optimization algorithms exhibit inherent randomness, multiple independent
    runs are required to obtain statistically meaningful results for algorithm evaluation, analysis,
    and comparison. The proposed environment supports the concurrent execution of such runs, thereby
    significantly reducing both execution time and energy consumption. Concurrent runs can be
    performed either for a single algorithm-problem pair or for an algorithm evaluated on a
    benchmark suite consisting of multiple optimization problems. The environment supports execution
    within a single process using multiple threads, as well as distributed execution across multiple
    processes (nodes), where all processes are configured with a predefined number of threads. It
    also maintains a collection of optimization runs, where each run is defined by a particular
    algorithm and optimization problem. In the thread-based design, all threads share access to a
    synchronized work queue. Whenever a thread becomes idle, it retrieves the index of the next
    available run and executes the corresponding optimization task. If no unprocessed runs remain,
    the thread terminates. This dynamic scheduling mechanism ensures efficient utilization of all
    available threads while maintaining a balanced workload.

\begin{figure*}[pos=t!]
        \centering
        \includegraphics[width=0.90\textwidth]{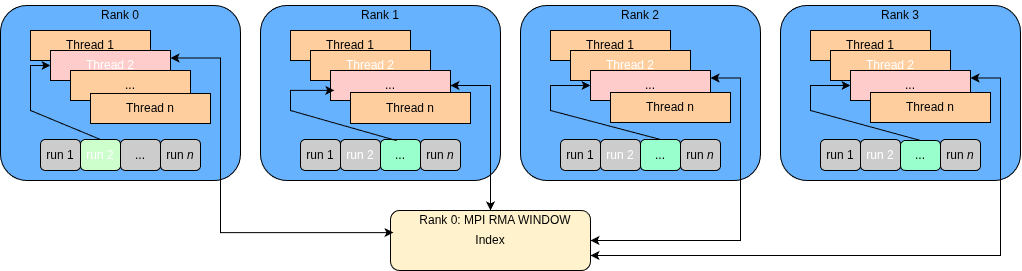}
        \caption{Dynamic assignment of optimization runs across nodes and threads.}
        \label{fig:run_computing}
    \end{figure*}

    For distributed execution, runs are assigned using a global dynamic work queue based on
    one-sided MPI Remote Memory Access (RMA), as illustrated in Fig.~\ref{fig:run_computing}. All
    processes maintain an identical view of the run list, while the process with rank~0 exposes a
    shared counter through an MPI window. During execution, all processes enter a passive-target
    communication epoch. In this mode, only the processes accessing the counter participate in
    the communication, whereas the process with rank~0, which hosts the counter, remains passive and
    does not need to call any MPI function to serve these requests. Consequently, it can execute
    optimization runs like any other process. Whenever a worker thread requires a new run, it obtains the next available
    run index through an atomic operation on the shared counter. The returned value uniquely
    identifies the assigned run. If the retrieved index exceeds the number of available runs, the
    thread terminates; otherwise, it executes the corresponding optimization task. The procedure
    continues until all runs have been assigned and completed, after which the MPI window is
    released. To prevent contention during intensive multithreaded RMA communication, requests for
    new run indices are handled by a dedicated thread, ensuring that only one thread accesses the
    global counter at a time and avoiding massive concurrent accesses to the counter. This design
    provides dynamic assignment of optimization runs across nodes and threads with minimal
    synchronization overhead.

    \section{Experimental Results}
    \label{sec:experimental-results}
    To demonstrate the capabilities of the proposed programming and computational model, we
    conducted experiments on the VEGA supercomputer~\citep{vega26}. The experiments were performed
    on compute nodes equipped with two AMD EPYC 7H12 processors and four NVIDIA A100 GPUs. Each
    processor provides 64 CPU cores, whereas each A100 GPU consists of 108 streaming
    multiprocessors, comprising 6912 FP32 CUDA cores and 3456 FP64 arithmetic units. The nodes are
    interconnected through a high-speed InfiniBand HDR100 network. The proposed SSCE environment was
    compiled with G++ (GCC 13.3.0) compiler, the CUDA 13.3 was used for GPU-based acceleration and
    Open MPI 5.0.3 was used for distributed execution. For the experiments, we selected three
    well-known optimization algorithms: DE$^{*}$, jDE~\citep{brest06}, and L-SHADE~\citep{tanabe14}.
    The DE$^{*}$ algorithm is a modified variant of DE~\citep{storn97,storn95} derived from the
    implementations in EvoX~\citep{huang25} and EvoTorch~\citep{toklu23}. To facilitate efficient
    vectorized implementation, it relaxes the original DE requirement that the three individuals
    used to generate a new candidate solution must be mutually distinct. This DE$^{*}$ enables us to
    compare the performance of the proposed environment with that of EvoX and EvoTorch. The jDE
    algorithm was chosen to investigate the influence of different fixed population sizes on
    parallel optimization performance, whereas L-SHADE was selected because it forms the basis of
    many state-of-the-art differential evolution algorithms and it incorporates a population size
    reduction mechanism. The control parameters of all algorithms were configured according to their
    original publications. For DE$^{*}$ and jDE, only the population size was varied.
    DE$^{*}_{1280}$ uses a population of 1280 individuals, whereas jDE was evaluated with two
    population sizes: 384 and 1280 individuals, denoted as jDE$_{384}$ and jDE$_{1280}$,
    respectively. To support experiments with a runtime limit, the population size reduction
    mechanism of L-SHADE was adapted. The original version adjusts the population size exclusively
    as a function of \textit{NFEs}. In our experiment, an additional runtime-based reduction rule
    was incorporated. The new rule follows the same principle as the original formulation, in which
    \textit{NFEs} is replaced by the elapsed runtime, as shown in the following equation:

    \begin{equation}
        \textit{Np} = \text{round}\left( \textit{Np}^{init} - \frac{runtime}{runtime_{lmt}}
                                      \cdot \left( \textit{Np}^{init} -
                                                \textit{Np}^{min} \right) \right),
        \label{eq:lshade-runtime}
    \end{equation}

    \noindent
    where \textit{Np} denotes the next population size, $\textit{Np}^{init}=18\textit{D}$ is the initial
    population size, $\textit{Np}^{min}=4$ is the minimum population size, $runtime$ is the elapsed
    optimization time, and $runtime_{lmt}$ denotes the predefined runtime limit. 
    
    To evaluate the efficiency of the proposed models, we employed both fixed-target and
    fixed-budget approaches. In the fixed-target approach, algorithms were required to achieve a
    predefined solution quality. In the fixed-budget approach, optimization runs were limited by a
    predefined runtime budget. The following metrics were used to quantify the performance of the
    proposed solvers. Energy reduction ($E_r$) was computed as the relative decrease in energy
    consumption between sequential and parallel execution, whereas the energy ratio ($E_{x}$)
    represents the ratio between these two energy consumption values:

    \begin{equation}
        E_r = \frac{E_s - E_p}{E_s}; \qquad E_{x} = \frac{E_s}{E_p}
    \end{equation}

    \noindent
    where $E_s$ and $E_p$ denote the estimated energy consumption of the sequential and parallel
    solver, respectively. Energy consumption was measured using the \texttt{sacct} tool, which
    reports energy consumption collected by the Slurm workload manager. The reported energy
    consumption values may slightly deviate from the actual energy consumption due to measurement
    accuracy limitations and system-level overheads. However, the exclusive allocation of compute
    nodes minimizes interference from other workloads and ensures consistent conditions for
    comparative evaluation. 
    
    The evaluation throughput ($T_e$) was defined as the number of candidate
    solutions evaluated per second within a single optimization run and was calculated as:

    \begin{equation}
        T_e = \frac{\textit{NFEs}}{R},
    \end{equation}

    \noindent
    where \textit{NFEs} is the number of function evaluations performed during optimization and $R$
    denotes the total optimization runtime. The evaluation throughput speedup ($S_t$) and runtime
    speedup ($S_r$) were calculated as:

    \begin{equation}
        S_t = \frac{T_p}{T_s}, \qquad S_r = \frac{R_s}{R_p},
    \end{equation}

    \noindent
    where $T_s$ and $T_p$ represent the evaluation throughput, whereas $R_s$ and $R_p$ represent the
    runtime for the sequential and parallel solvers, respectively. All metrics were reported as mean
    values over 25 independent runs or the number of runs specified by the benchmark suites.

    Solvers were evaluated using the Weierstrass function together with the CEC'17~\citep{cec17} and
    CEC'13 LSGO~\citep{cec13lsgo} benchmark suites. The Weierstrass function is defined as:

    \begin{equation}
    \begin{aligned}
        f(\mathbf{x})=
        \sum_{i=1}^{D}\sum_{k=0}^{20} a_k
        \cos\bigl(b_k(x_i+0.5)\bigr) -
        D\sum_{k=0}^{20} a_k \cos\left(\frac{b_k}{2}\right), \\
        \qquad a_k=2^{-k},
        \qquad b_k=2\pi\,3^k.
    \end{aligned}
    \end{equation}

    \noindent
    For high-dimensional problems, the Weierstrass function is computationally demanding, making it
    suitable for demonstrating the advantages of the proposed computational model. Additionally, we
    employed the CEC'17 and CEC'13 LSGO benchmark suites. The CEC'17 benchmark suite is widely used
    for evaluating population-based stochastic optimization algorithms on global optimization
    problems, whereas the CEC'13 LSGO benchmark suite is specifically designed for large-scale
    global optimization. Using selected benchmark functions, we evaluated the performance of the
    parallel solvers across different problem dimensions, $D \in \{10, 30, 50, 100, 1000, 2000\}$.

    \subsection{Algorithm-level parallelization performance} 
    \label{subsec:parallel-algorithm2} 
    
    The performance of the proposed parallel algorithms was evaluated on the Weierstrass function
    with $D=2000$ through 25 independent runs on a single VEGA node with exclusive access. To
    evaluate distributed execution, the same experiment was repeated on six nodes, each with
    exclusive access.

    \subsubsection{Fixed-budget CPU approach}

    \begin{figure*}[pos=t!]
        \centering
        \begin{subfigure}[b]{0.40\textwidth}
            \centering
            \includegraphics[width=\linewidth]
            {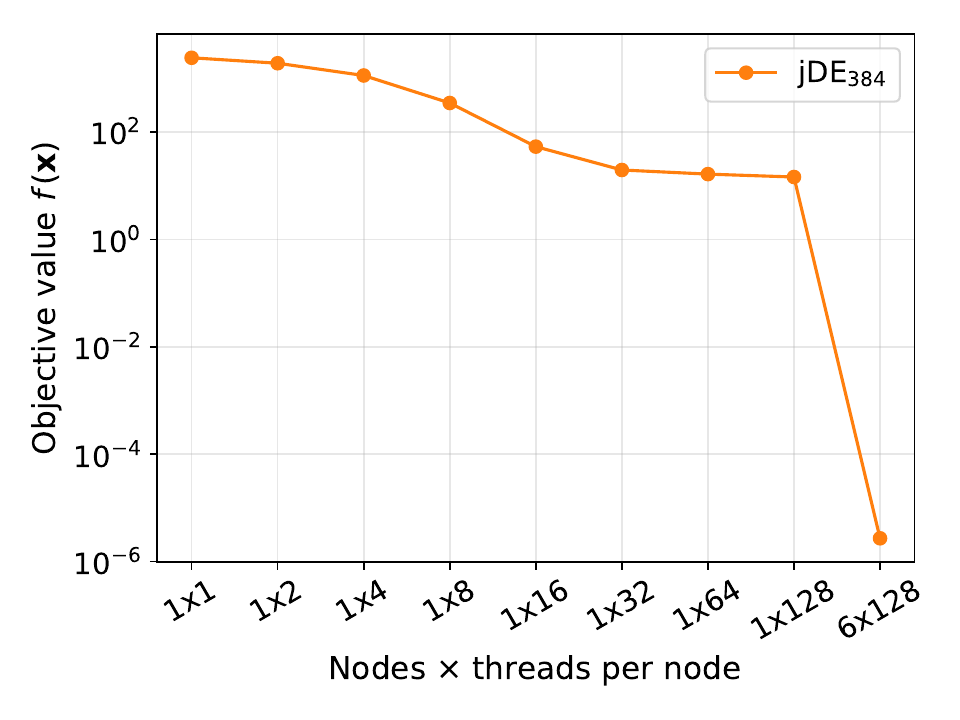}
            \caption{Solution quality achieved by jDE$_{384}$}
            \label{fig:Weierstrass:runtime:jDE:Np384}
        \end{subfigure}
        \hspace{1cm}
        \begin{subfigure}[b]{0.40\textwidth}
            \centering
            \includegraphics[width=\linewidth]
            {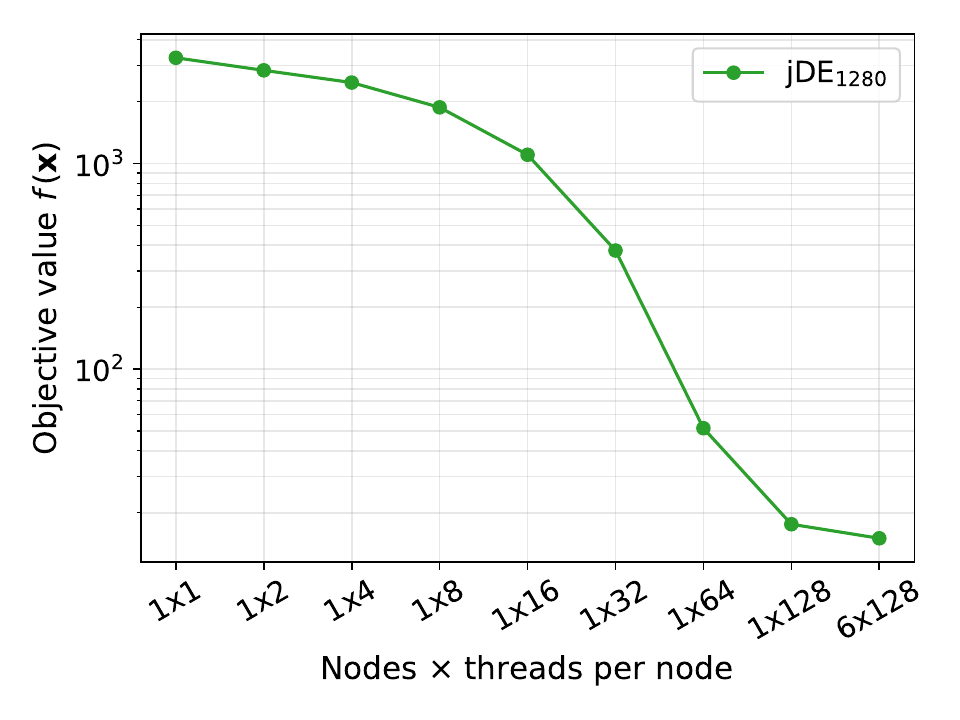}
            \caption{Solution quality achieved by jDE$_{1280}$}
            \label{fig:Weierstrass:runtime:jDE:Np1280}
        \end{subfigure}

        \begin{subfigure}[b]{0.40\textwidth}
            \centering
            \includegraphics[width=\linewidth]
            {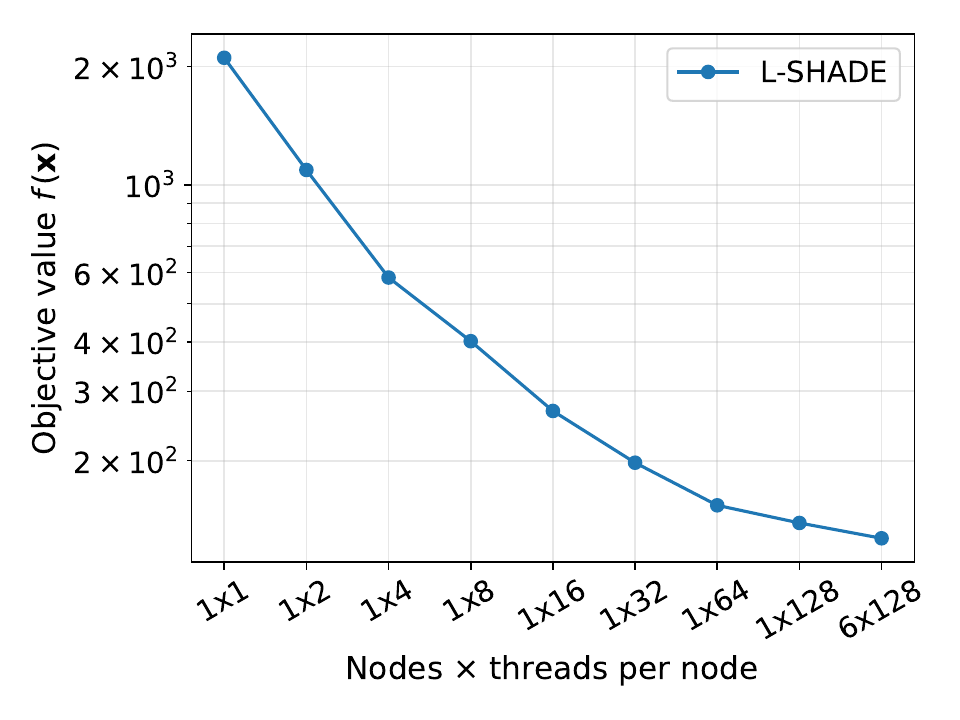}
            \caption{Solution quality achieved by L-SHADE}
            \label{fig:Weierstrass:runtime:L-SHADE}
        \end{subfigure}
        \hspace{1cm}
        \begin{subfigure}[b]{0.40\textwidth}
            \centering
            \includegraphics[width=\linewidth]
            {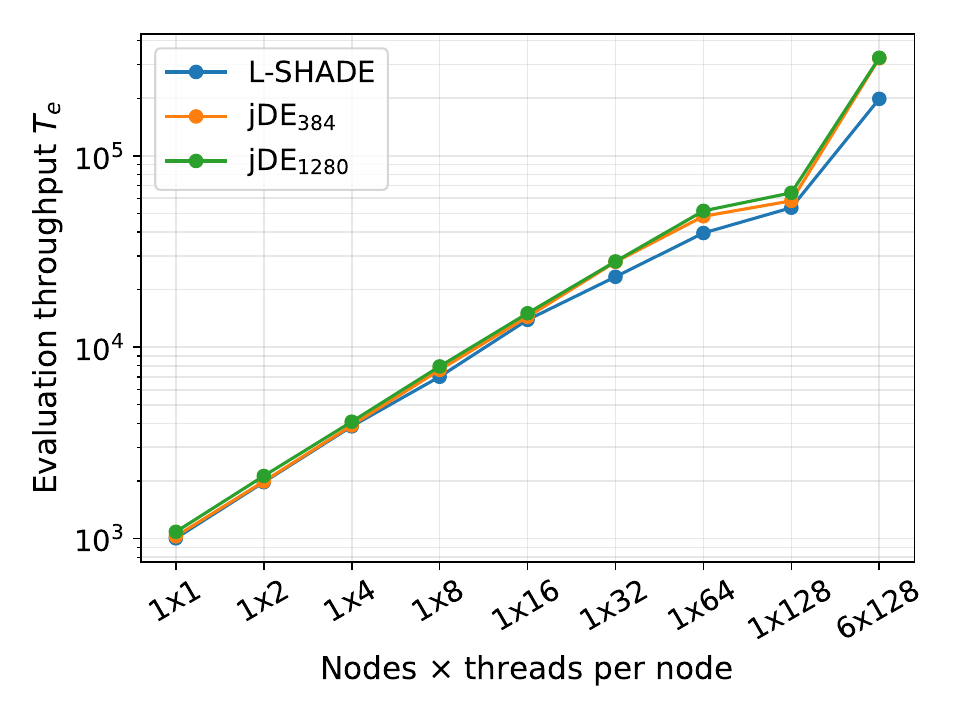}
            \caption{Evaluation throughput}
            \label{fig:Weierstrass:runtime:speed}
        \end{subfigure}
        \caption{Performance comparison of the proposed parallel solvers on the Weierstrass function
        ($D=2000$) under the fixed-budget approach with a runtime limit of 100\,s. Results are
        averaged over 25 independent runs.}
        \label{fig:Weierstrass:runtime}
    \end{figure*}

    In the fixed-budget approach (Fig.~\ref{fig:Weierstrass:runtime}), the solvers were evaluated
    with a runtime limit of 100\,s. The results indicate that solvers using more threads achieved
    substantially higher evaluation throughput (Fig.~\ref{fig:Weierstrass:runtime:speed}), which is
    reflected in improved solution quality (Figs.~\ref{fig:Weierstrass:runtime:jDE:Np384},
    \ref{fig:Weierstrass:runtime:jDE:Np1280} and \ref{fig:Weierstrass:runtime:L-SHADE}). Compared
    with single-threaded execution, the evaluation throughput with 128 threads increased by factors
    of 56.6, 59.1, and 53.4 for jDE$_{384}$, jDE$_{1280}$, and L-SHADE, respectively. For
    single-threaded execution, the mean objective values were 2450.3, 3268.3, and 2104.9, whereas
    with 128 threads they improved to 14.7, 17.6, and 139.1 for jDE$_{384}$, jDE$_{1280}$, and
    L-SHADE, respectively. The figures also include results from distributed execution on six nodes,
    each running 128 threads. Information about the best solutions found was exchanged every 0.5
    seconds. In addition, jDE employed a different optimization strategy on each node. The following
    strategies were used: \texttt{rand/1/bin}, \texttt{rand/2/bin}, \texttt{current-to-rand/1/bin},
    \texttt{best/1/bin}, \texttt{best/2/bin}, and \texttt{current-to-best/1/bin} \citep{DAS16}. The
    first three strategies emphasize exploration, whereas the last three strategies emphasize
    exploitation. Compared with single-node execution, distributed execution with periodic exchange
    of the best solutions achieved further improvements in objective value, reaching
    $2.71\times10^{-6}$, 15.0, and 127.2 for jDE$_{384}$, jDE$_{1280}$, and L-SHADE, respectively.
    For jDE$_{384}$, the solution quality achieved on six nodes was substantially better than that
    obtained on a single node. This behavior can be attributed to the use of multiple optimization
    strategies across nodes. Some nodes emphasize exploration, whereas others emphasize
    exploitation. By exchanging information about the best solutions found, optimization strategies
    can complement each other, leading to improved convergence and overall optimization performance.
    The improvement is less pronounced for jDE$_{1280}$ and L-SHADE because their larger population
    sizes lead to optimization with slower convergence. Nevertheless, a noticeable improvement is
    also observed for L-SHADE, even though in this case all nodes employ the same optimization
    strategy.

    \subsubsection{Fixed-target CPU approach}

    \begin{figure*}[pos=t!]
        \centering
        \begin{subfigure}[b]{0.40\textwidth}
            \centering
            \includegraphics[width=\linewidth]
            {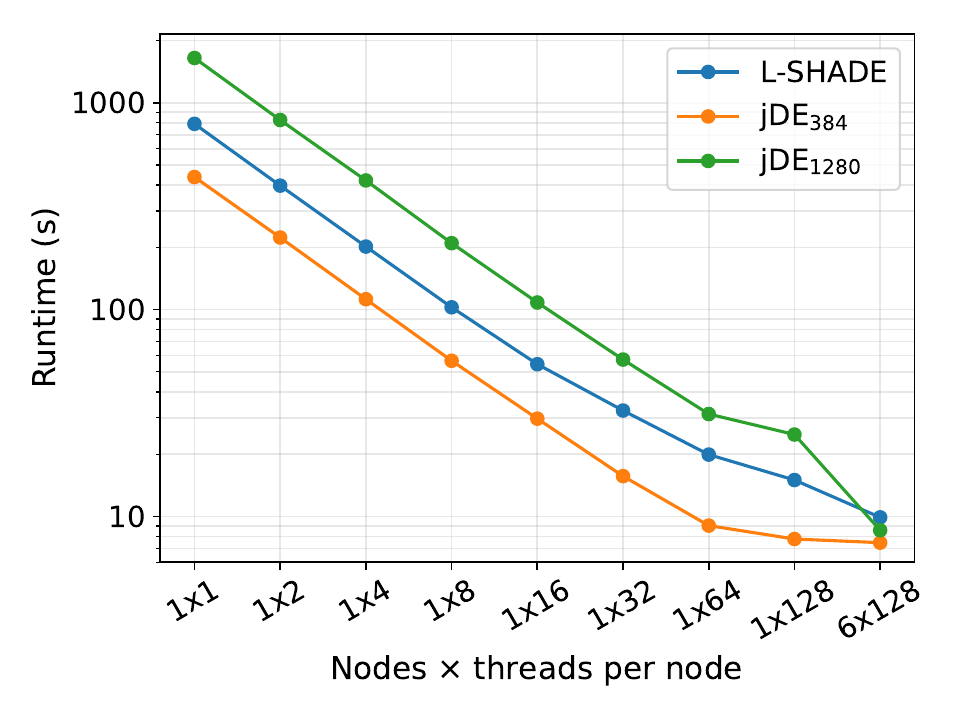}
            \caption{Runtime}
            \label{fig:Weierstrass:target:runtime}
        \end{subfigure}
        \hspace{1cm}
        \begin{subfigure}[b]{0.40\textwidth}
            \centering
            \includegraphics[width=\linewidth]
            {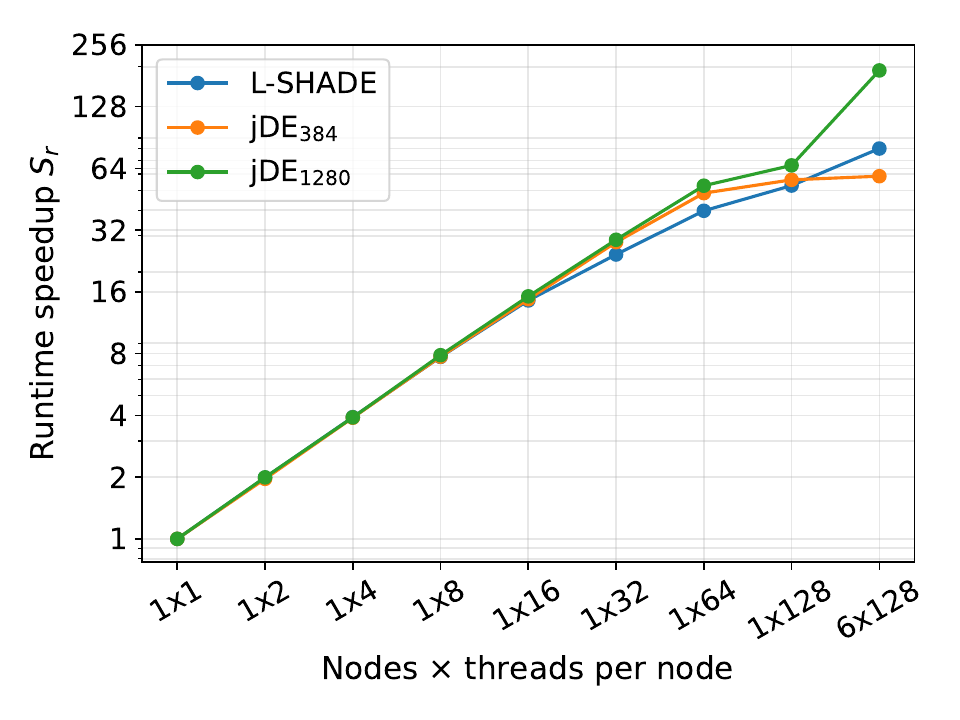}
            \caption{Runtime speedup relative to one thread}
            \label{fig:Weierstrass:target:runtime:speedup}
        \end{subfigure}

        \begin{subfigure}[b]{0.40\textwidth}
            \centering
            \includegraphics[width=\linewidth]
            {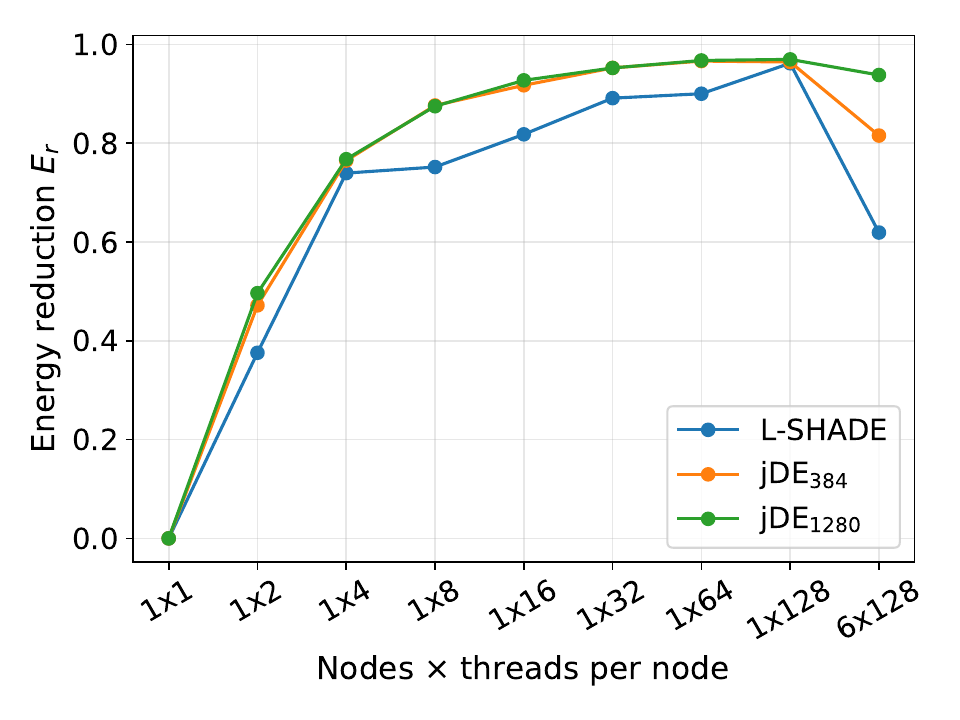}
            \caption{Energy reduction relative to one thread}
            \label{fig:Weierstrass:target:energy}
        \end{subfigure}
        \hspace{1cm}
        \begin{subfigure}[b]{0.40\textwidth}
            \centering
            \includegraphics[width=\linewidth]
            {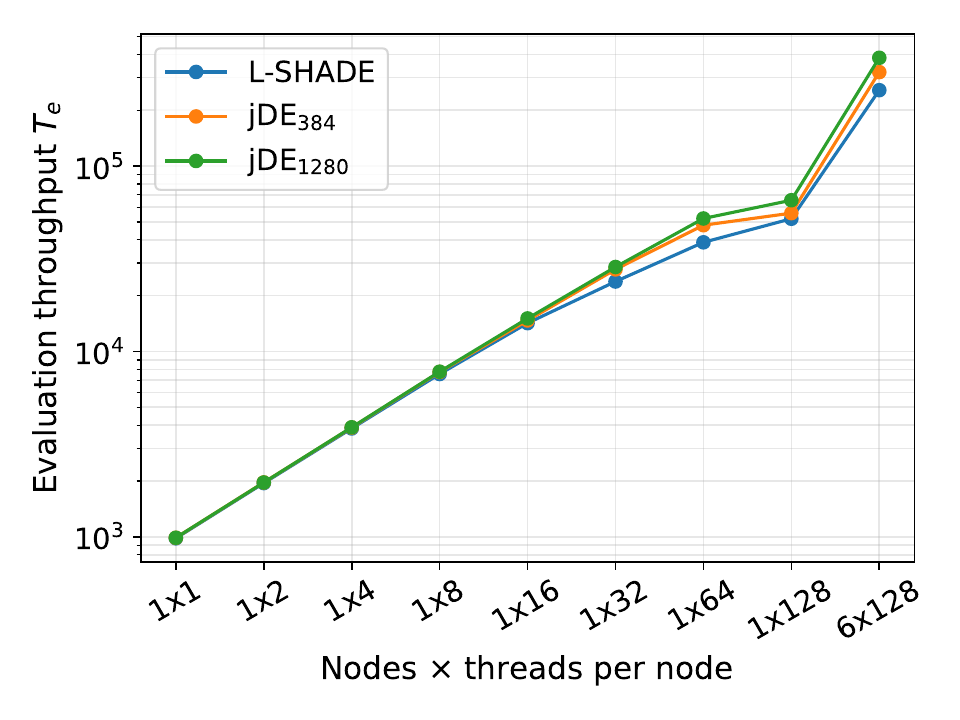}
            \caption{Evaluation throughput}
            \label{fig:Weierstrass:target:speed}
        \end{subfigure}
        \caption{Performance comparison of the parallel solvers on the Weierstrass function
        ($D=2000$) under the fixed-target approach with a target objective value of 1000. Results
        are averaged over 25 independent runs. The L-SHADE algorithm was additionally limited with a
        maximum \textit{NFEs} of $10^6$.}
        \label{fig:Weierstrass:target}
    \end{figure*}

        \begin{table*}[pos=b!]
        \centering
        \small
        \caption{Mean energy consumption per run and average power for the fixed-target CPU
        approach on the Weierstrass function ($D=2000$). Values are based on 25 runs.}
        \label{tab:Weierstrass:target-energy-power}
        \begin{tabular}{lrrcrr}
            \hline
            & \multicolumn{2}{c}{Mean energy per run [kJ]} & Energy & \multicolumn{2}{c}{Average run power
            [W]} \\ \cline{2-3} \cline{5-6}
            Algorithm & 1 thread & 128 threads & reduction $E_r$ & 1 thread & 128 threads \\
            \hline
            jDE$_{384}$  & 114.7 & 4.1  & 0.964 & 262 & 526 \\
            jDE$_{1280}$ & 434.8 & 13.2 & 0.970 & 264 & 531 \\
            L-SHADE      & 188.8 & 7.2 & 0.962 & 239 & 486 \\
            \hline
        \end{tabular}
    \end{table*}

    In the fixed-target approach (Fig.~\ref{fig:Weierstrass:target}), the parallel solvers achieved
    the same target objective value of 1000 while substantially reducing both runtime
    (Fig.~\ref{fig:Weierstrass:target:runtime}) and energy consumption
    (Fig.~\ref{fig:Weierstrass:target:energy}) in comparison to the single-threaded solvers. In this
    scenario, the L-SHADE algorithm was additionally limited with maximum \textit{NFEs} $=
    10^6$. This stopping criterion is required for the population-size reduction mechanism. 
    
    The mean runtimes of the single-threaded runs were 437.5\,s, 1646.8\,s, and 790.0\,s for
    jDE$_{384}$, jDE$_{1280}$, and L-SHADE, respectively. Using 128 threads on a single node, the
    mean runtimes decreased to 7.8\,s, 24.9\,s, and 14.8\,s, respectively. With distributed
    execution on six nodes, these runtimes were further reduced to 7.5\,s, 8.6\,s, and 9.9\,s,
    respectively. The corresponding runtime speedups and energy reductions relative to the
    single-threaded runs, and evaluation throughput are shown in
    Figs.~\ref{fig:Weierstrass:target:runtime:speedup}, \ref{fig:Weierstrass:target:energy}, and
    \ref{fig:Weierstrass:target:speed}. With 128 threads on a single node, the runtime speedup
    reached factors of 56.1, 66.2, and 53.4 while energy consumption was reduced by 0.964, 0.970,
    and 0.962 for jDE$_{384}$, jDE$_{1280}$, and L-SHADE, respectively. To put these savings into
    perspective, Table~\ref{tab:Weierstrass:target-energy-power} reports the mean energy consumption
    per run and the average power attributed to single-threaded and 128-thread runs. We observed
    that the average power consumption of the 128-thread runs was higher than that of the
    single-threaded, but the mean energy consumption per run was substantially lower due to the
    significantly reduced runtime. The mean energy consumptions for single-threaded runs were
    114.7\,kJ, 434.8\,kJ, and 188.8\,kJ, whereas they decreased to 4.1\,kJ, 13.2\,kJ, and 7.2\,kJ
    for jDE$_{384}$, jDE$_{1280}$, and L-SHADE, respectively, when using 128 threads. In contrast,  
    although distributed runs further increased runtime speedup to 58.6, 192.1, and 80.0 for
    jDE$_{384}$, jDE$_{1280}$, and L-SHADE, respectively, they did not yield additional energy
    savings compared with single-node runs because of the higher overall hardware utilization.

    \subsubsection{Impact of Problem Dimension in a CPU-Based Approach}
    \begin{figure*}[pos=t!]
        \centering
        \begin{subfigure}[b]{0.32\textwidth}
            \centering
            \includegraphics[width=\linewidth]
            {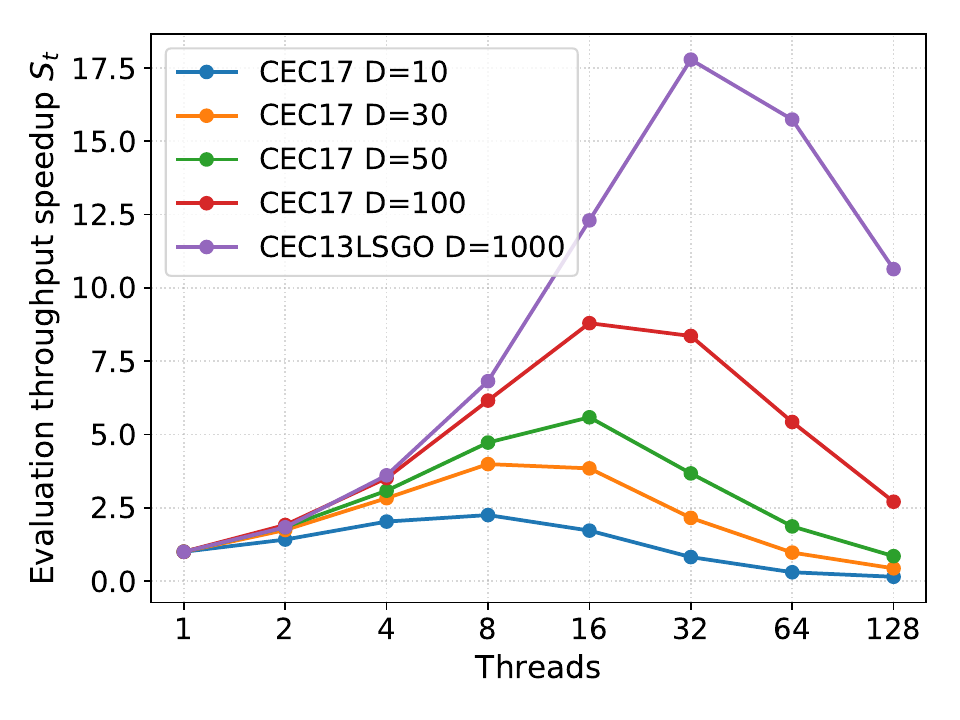}
            \caption{jDE$_{384}$}
            \label{fig:speedup:jDE384}
        \end{subfigure}
        \hfill
        \begin{subfigure}[b]{0.32\textwidth}
            \centering
            \includegraphics[width=\linewidth]
            {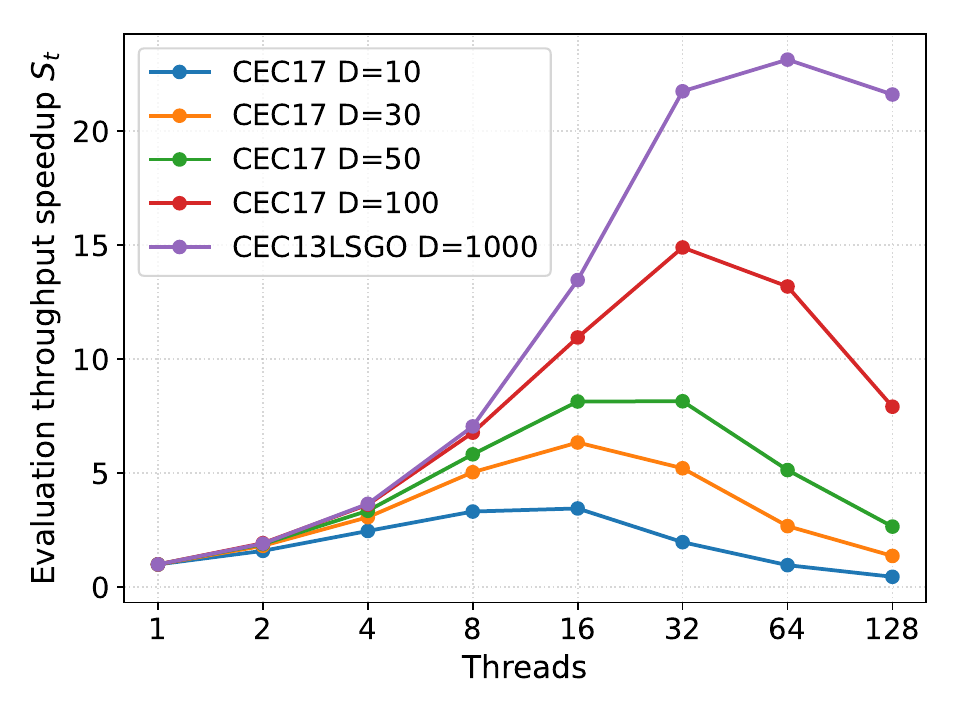}
            \caption{jDE$_{1280}$}
            \label{fig:speedup:jDE1280}
        \end{subfigure}
        \hfill
        \begin{subfigure}[b]{0.32\textwidth}
            \centering
            \includegraphics[width=\linewidth]
            {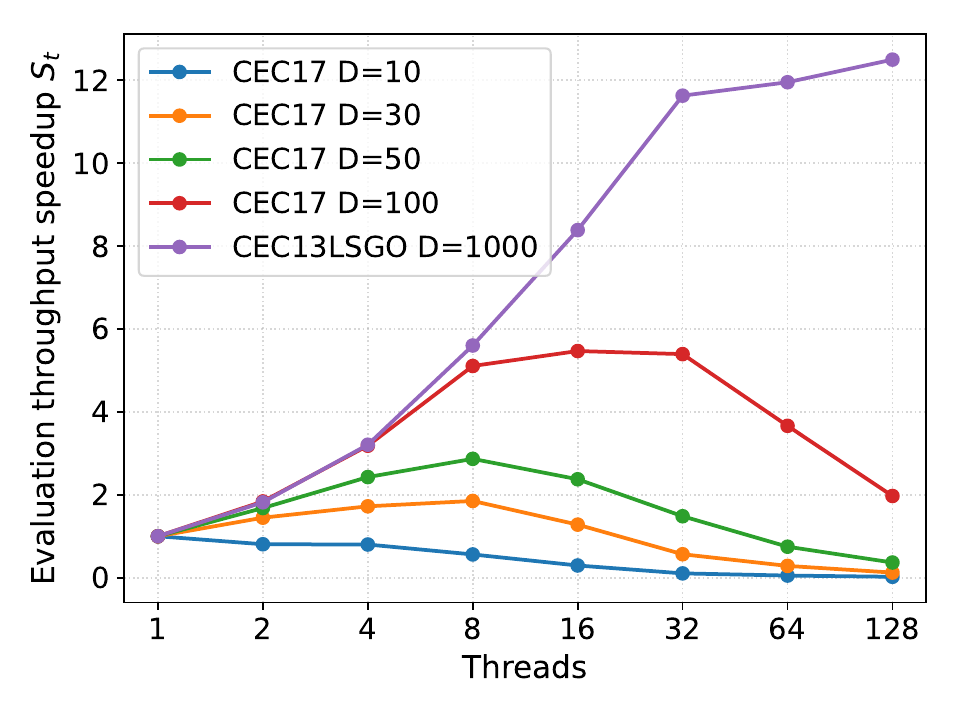}
            \caption{L-SHADE}
            \label{fig:speedup:LSHADE}
        \end{subfigure}
        \caption{The evaluation throughput speedup of the parallel solvers on the CEC'17 and CEC'13
        LSGO benchmark functions. The speedup is calculated relative to the single-threaded
        execution runs. Results are averaged over all functions and all independent runs per
        function.}
        \label{fig:speedup:cec}
    \end{figure*}

    We further investigated the impact of problem dimension on the performance of the parallel
    solvers by evaluating them on the CEC'17 and CEC'13 LSGO benchmark suites. A fixed-budget
    approach was employed, in which the optimization process was limited to a predefined number of
    function evaluations (\textit{NFEs}), following the settings specified in the corresponding
    technical reports~\citep{cec17,cec13lsgo}.

    Figure~\ref{fig:speedup:cec} presents the evaluation throughput speedup $S_t$ achieved by the
    parallel solvers relative to their single-threaded counterparts. As demonstrated in the previous
    experiments, increased evaluation throughput leads to improved optimization performance. By
    analyzing the achieved speedups across benchmark functions of different dimensionalities, we can
    assess the impact of problem dimension on the effectiveness of the proposed parallelization
    model. The results show that larger problem dimensions generally lead to higher speedups. This
    behavior is expected because higher-dimensional optimization problems require more computational
    effort per function evaluation, resulting in a larger parallel fraction of the program and more
    effective utilization of the available CPU resources. The results further indicate that the
    maximum speedup is achieved at different thread counts depending on both the problem dimension
    and the optimization algorithm. For the lowest considered dimension ($D=10$), the maximum
    speedup was achieved with 8 ($S_t = 2.2$), 16 ($S_t = 3.4$), and 1 ($S_t = 1.0$) threads, and
    for the largest considered dimension ($D=1000$) with 32 ($S_t = 17.8$), 64 ($S_t = 23.1$), and
    128 ($S_t = 12.5$) threads for jDE$_{384}$, jDE$_{1280}$, and L-SHADE, respectively. The results
    obtained with jDE further indicate that population size influences the achievable speedup.
    Larger populations increase the computational workload and thereby improve the utilization of
    parallel resources. However, they also require more generations to converge, potentially
    reducing optimization efficiency. Consequently, population size should be selected carefully to
    balance parallel efficiency and convergence speed.

    \subsubsection{Fixed-target CPU--GPU approach}
    To demonstrate the capabilities of the proposed computational model in a hybrid CPU--GPU
    environment, we evaluated the DE$^{*}_{1280}$ and L-SHADE algorithms on the Weierstrass function
    with $D=2000$ using a fixed-target approach with a target objective value of 1000. Both CPU-only
    and hybrid CPU--GPU executions were considered. Because of the population-size reduction
    mechanism of L-SHADE, the algorithm was limited to a maximum {\it NFEs} $ = 10^6$.
    
    \begin{figure*}[pos=t!]
        \centering
        \hfill
        \begin{subfigure}[b]{0.3\textwidth}
            \centering
            \includegraphics[width=\linewidth]
            {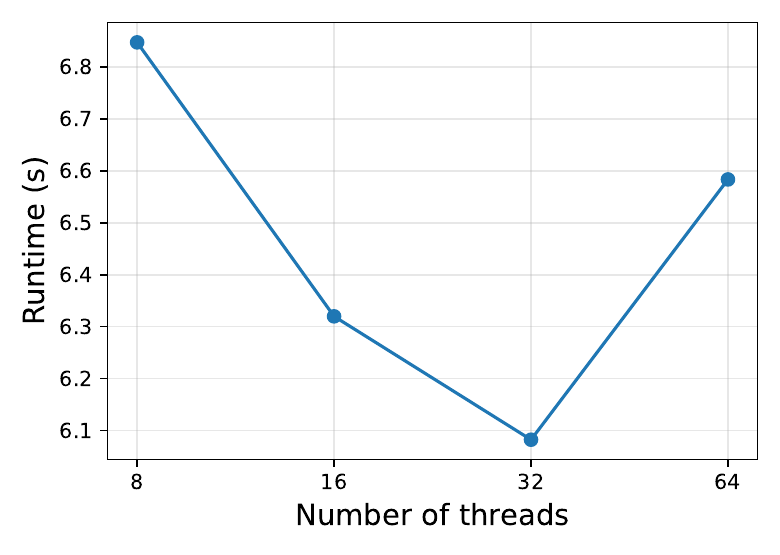}
            \caption{1 GPU with chunk size 40.}
            \label{fig:LSHADE::threads:gpu1}
        \end{subfigure}
        \hfill
        \begin{subfigure}[b]{0.3\textwidth}
            \centering
            \includegraphics[width=\linewidth]
            {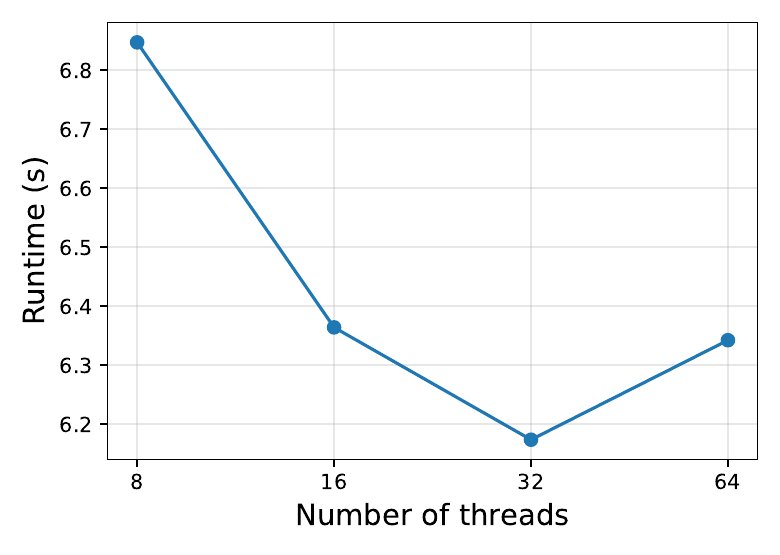}
            \caption{2 GPUs with chunk size 80.}
            \label{fig:LSHADE::threads:gpu2}
        \end{subfigure}
        \hfill
        \begin{subfigure}[b]{0.3\textwidth}
            \centering
            \includegraphics[width=\linewidth]
            {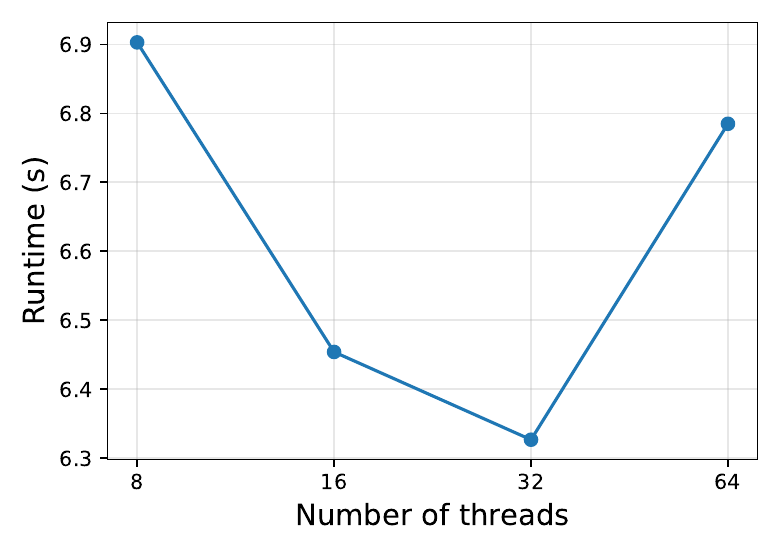}
            \caption{4 GPUs with chunk size 40.}
            \label{fig:LSHADE::threads:gpu4}
        \end{subfigure}
        \hfill

        \hfill
        \begin{subfigure}[b]{0.3\textwidth}
            \centering
            \includegraphics[width=\linewidth]
            {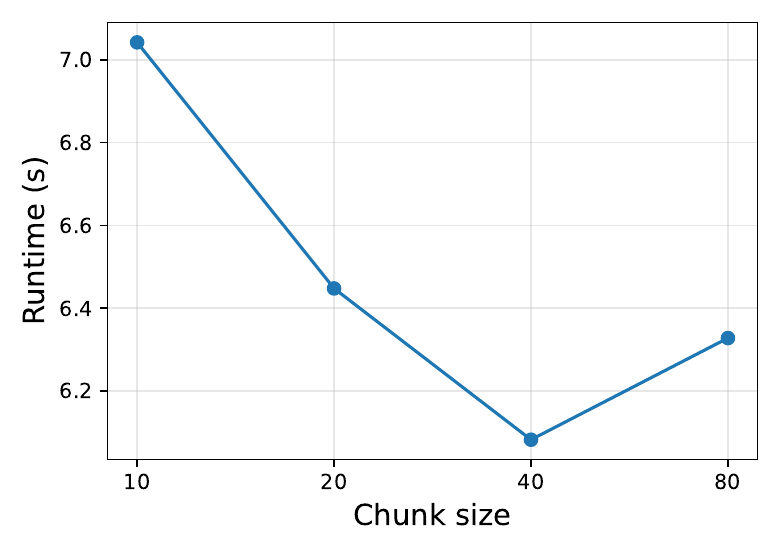}
            \caption{1 GPU with 32 threads.}
            \label{fig:LSHADE::chunk:gpu1}
        \end{subfigure}
        \hfill
        \begin{subfigure}[b]{0.3\textwidth}
            \centering
            \includegraphics[width=\linewidth]
            {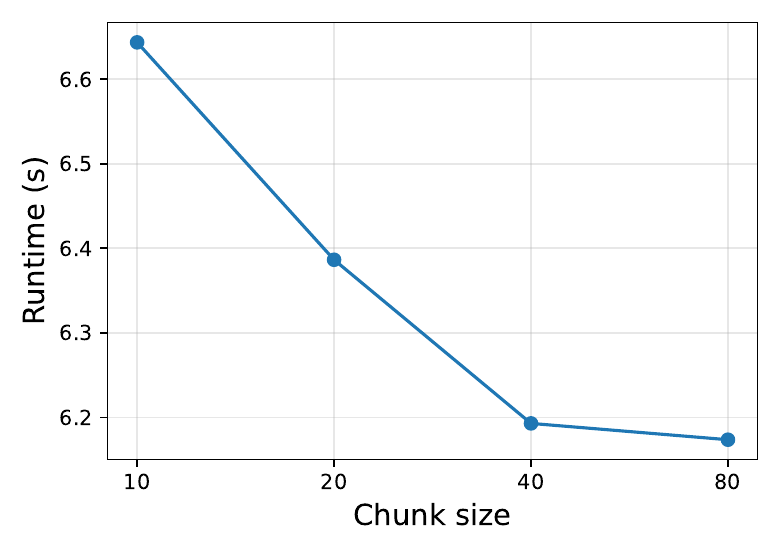}
            \caption{2 GPUs with 32 threads.}
            \label{fig:LSHADE::chunk:gpu2}
        \end{subfigure}
        \hfill
        \begin{subfigure}[b]{0.3\textwidth}
            \centering
            \includegraphics[width=\linewidth]
            {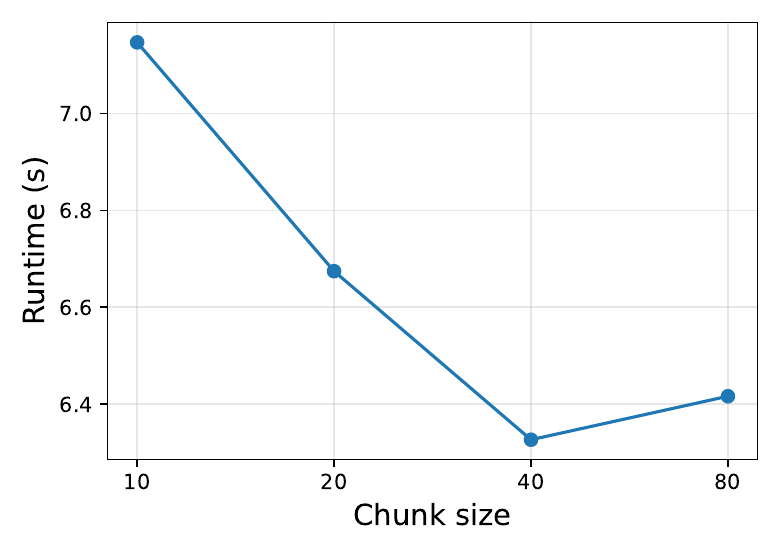}
            \caption{4 GPUs with 32 threads.}
            \label{fig:LSHADE::chunk:gpu4}
        \end{subfigure}
        \hfill

        \caption{Runtime of the parallel L-SHADE algorithm using hybrid parallelization (CPU--GPU)
        on the Weierstrass function ($D=2000$) under the fixed-target approach with a target
        objective value of 1000 and maximum \textit{NFEs} of $10^6$. Results are averaged over 25
        independent runs.}
        \label{fig:Weierstrass:L-SHADE:config}
    \end{figure*}

    The proposed hybrid CPU--GPU execution model exposes two control parameters that can be
    adjusted to optimize performance: the number of threads and the chunk size. The number of
    threads determines how many CPU threads, or equivalently subpopulations, are used for parallel
    execution, while the chunk size specifies how many candidate solutions are processed by a CPU
    thread before being transferred to the GPU for evaluation. The optimal configuration of these
    parameters depends on the optimization algorithm, optimization problem, and the available
    hardware resources. To identify a suitable configuration for the experimental environment, we
    conducted a series of 25 independent runs using different combinations of thread counts and
    chunk sizes for both algorithms. The number of threads was varied among 8, 16, 32, and 64.
    Because DE$^{*}_{1280}$ employs a fixed population size of 1280, the chunk sizes were selected
    according to the number of threads. For example, when using 8 threads, the largest chunk size
    was $1280/8 = 160$. The remaining chunk sizes were obtained by repeatedly halving this value,
    resulting in chunk sizes of 160, 80, 40, 20, and 10. The minimum chunk size was set to 10
    because smaller chunk sizes would result in a large number of CPU--GPU transfers, reducing the
    overall performance. The same procedure was applied for 16, 32, and 64 threads. 
    
    \begin{table}[pos=b!]  
    \centering
    \caption{The best number of threads and chunk sizes for DE$^{*}_{1280}$ and L-SHADE algorithms for
    different numbers of GPUs. The Weierstrass function ($D=2000$) was used with the fixed-target
    approach (target = 1000) and 25 independent runs.}
    \label{tab:best_configs}
    \vspace{0.2cm}
    \begin{tabular}{llll}
    \hline
     Algorithm & GPUs & Threads & Chunk size \\
     \hline
     DE$^{*}_{1280}$  & 1 & 32 & 10 \\
     DE$^{*}_{1280}$  & 2 & 32 & 20 \\
     DE$^{*}_{1280}$  & 4 & 32 & 20 \\
     L-SHADE & 1 & 32 & 40 \\
     L-SHADE & 2 & 32 & 80 \\
     L-SHADE & 4 & 32 & 40 \\
     \hline
    \end{tabular}
    \end{table}

    Unlike DE$^{*}_{1280}$, L-SHADE does not use a fixed population size. Therefore, the chunk sizes
    were selected from the set \{10, 20, 40, 80\}. The performance achieved by different L-SHADE
    configurations is shown in Fig.~\ref{fig:Weierstrass:L-SHADE:config}. The results indicate that
    both parameters have a significant impact on performance. The best results were achieved with 32
    threads and chunk sizes of 40 and 80. Similarly, the best performance of DE$^{*}_{1280}$ was
    obtained with 32 threads and chunk sizes of 10 and 20. The configurations that achieved the best
    performance for different numbers of GPUs are summarized in Table~\ref{tab:best_configs}.

    \begin{figure*}[pos=t!]
        \centering
        \begin{subfigure}[b]{0.32\textwidth}
            \centering
            \includegraphics[width=\linewidth]
            {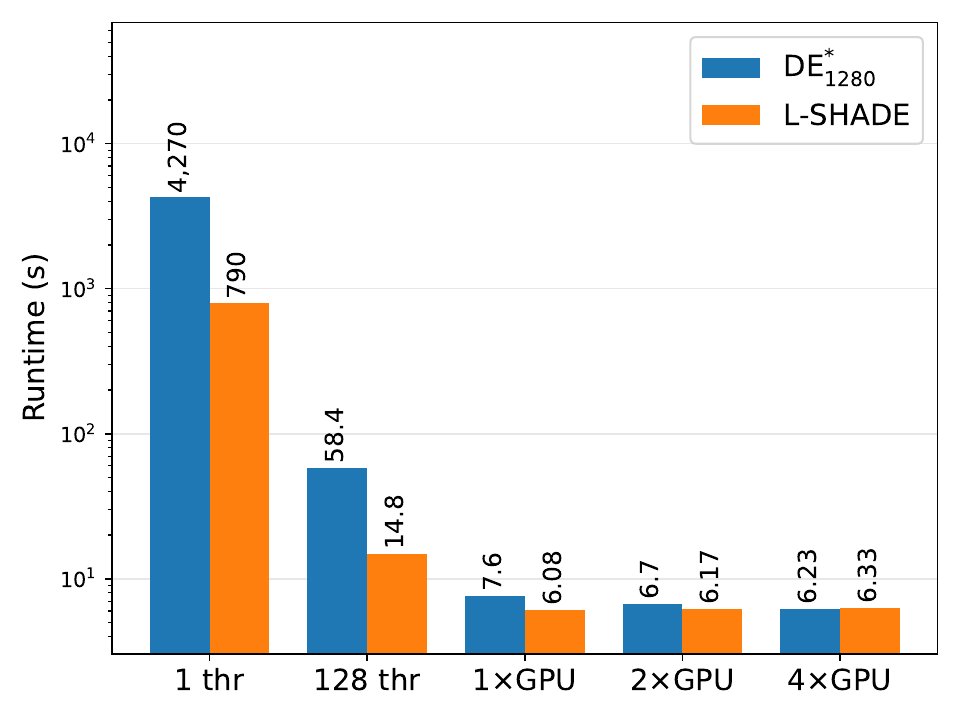}
            \caption{Runtime}
            \label{fig:runtime:DE}
        \end{subfigure}
        \hfill
        \begin{subfigure}[b]{0.32\textwidth}
            \centering
            \includegraphics[width=\linewidth]
            {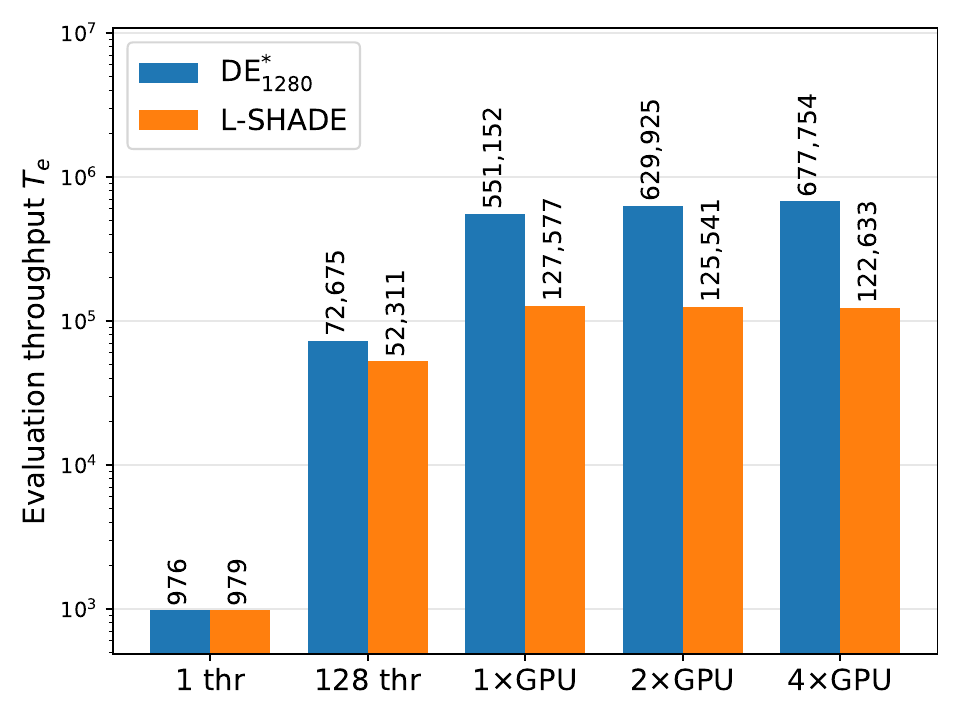}
            \caption{Throughput}
            \label{fig:throughput:DE}
        \end{subfigure}
        \hfill
        \begin{subfigure}[b]{0.32\textwidth}
            \centering
            \includegraphics[width=\linewidth]
            {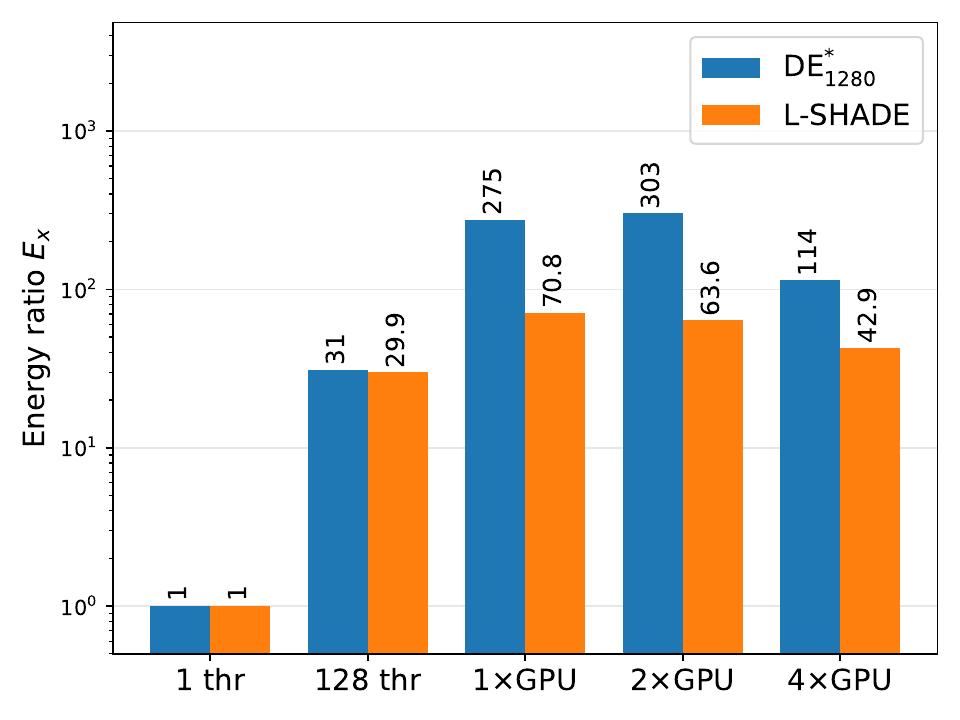}
            \caption{Energy ratio}
            \label{fig:energy:DE}
        \end{subfigure}
        \caption{Performance comparison between CPU-only and hybrid CPU--GPU execution for
        L-SHADE and DE$^{*}_{1280}$ on the Weierstrass function ($D=2000$) under the fixed-target
        approach with a target objective value of 1000. Results are averaged over 25 independent
            runs. The first two bars for each algorithm represent CPU-only execution, while the last
            three bars represent the best hybrid configurations (see Table~\ref{tab:best_configs}).}
        \label{fig:Weierstrass:DE}
    \end{figure*}

    To evaluate the performance of the proposed hybrid CPU--GPU execution model, we compared its
    best-perfor\-ming configurations with CPU-only execution for both algorithms. The results shown in
    Fig.~\ref{fig:Weierstrass:DE} indicate that hybrid CPU--GPU execution substantially reduces
    runtime and energy consumption while increasing evaluation throughput compared with CPU-only
    execution. For CPU-only execution using a single thread, the mean runtime of L-SHADE and
    DE$^{*}_{1280}$ was 790\,s and 4270\,s, respectively. Using 128 threads on a single node
    reduced the runtime to 14.8\,s and 58.4\,s, respectively. By additionally utilizing GPUs, the
    runtime was reduced even further. For L-SHADE, the shortest runtime of 6.08\,s was achieved
    using one GPU, whereas DE$^{*}_{1280}$ achieved its shortest runtime of 6.23\,s using four GPUs.
    Relative to the single-threaded CPU-only execution, this corresponds to runtime speedups of
    129.9 and 685.4 for L-SHADE and DE$^{*}_{1280}$, respectively. Compared with the 128-thread
    CPU-only execution, the corresponding speedups were 2.43 and 9.37. These improvements are
    primarily the result of increased evaluation throughput. For L-SHADE and DE$^{*}_{1280}$, the
    evaluation throughput increased from 979 and 976 (single-threaded CPU-only) to 127,577 and
    677,754 evaluations per second. The energy consumption was also reduced substantially. The
    ratios between the energy consumption of the single-threaded CPU-only execution and the most
    energy-efficient CPU--GPU configuration were 70.8 and 303.0 for L-SHADE and DE$^{*}_{1280}$.
    This means that the energy consumption was reduced by 0.986 and 0.997, respectively.
    Interestingly, the most energy-efficient configurations were obtained using one and two GPUs.
    When four GPUs were employed, the runtime decreased slightly for DE$^{*}_{1280}$ and increased
    slightly for L-SHADE compared with the best configuration. For L-SHADE, this can be attributed
    to the population size reduction, which is performed by a single thread, and to the
    computational cost of the objective function, which is insufficient to benefit from additional
    GPUs. In this case, the increase in energy consumption outweighed the minor changes in runtime,
    resulting in lower overall energy efficiency.

    \subsubsection{Comparison with related frameworks}
\begin{figure*}[pos=t!]
        \centering
        \begin{subfigure}[b]{0.32\textwidth}
            \centering
            \includegraphics[width=\linewidth]
            {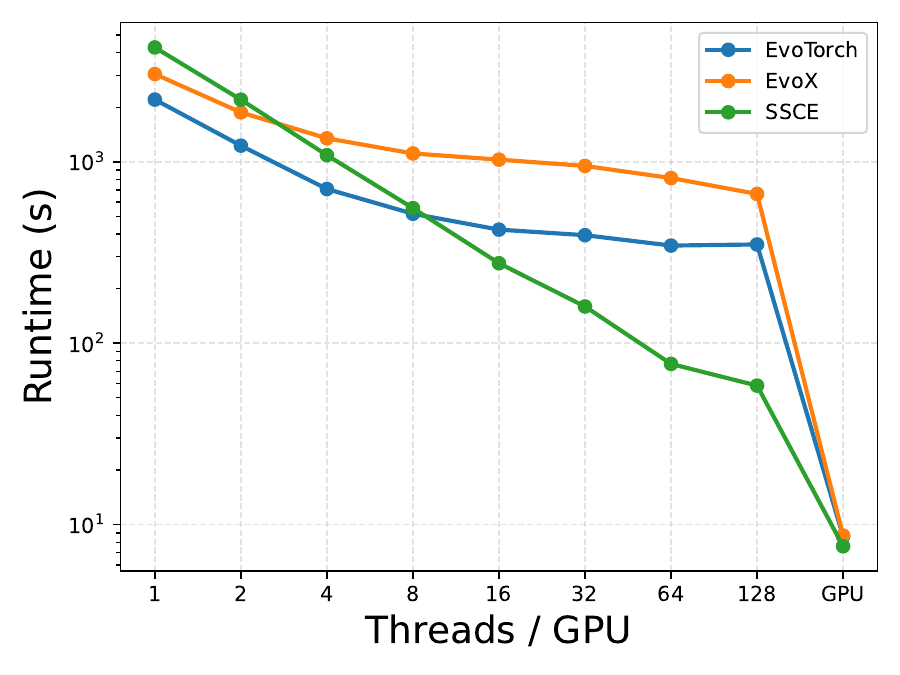}
            \caption{Mean runtime to target}
            \label{fig:cuda::DE::runtime}
        \end{subfigure}
        \hfill
        \begin{subfigure}[b]{0.32\textwidth}
            \centering
            \includegraphics[width=\linewidth]
            {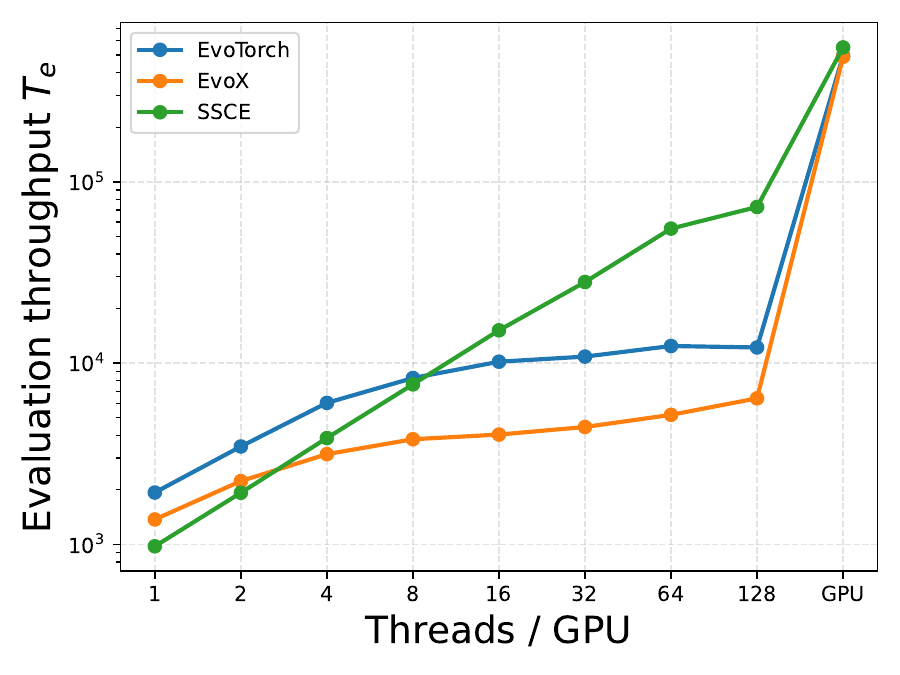}
            \caption{Mean evaluation throughput}
            \label{fig:cuda::DE::speed}
        \end{subfigure}
        \hfill
         \begin{subfigure}[b]{0.32\textwidth}
            \centering
            \includegraphics[width=\linewidth]
            {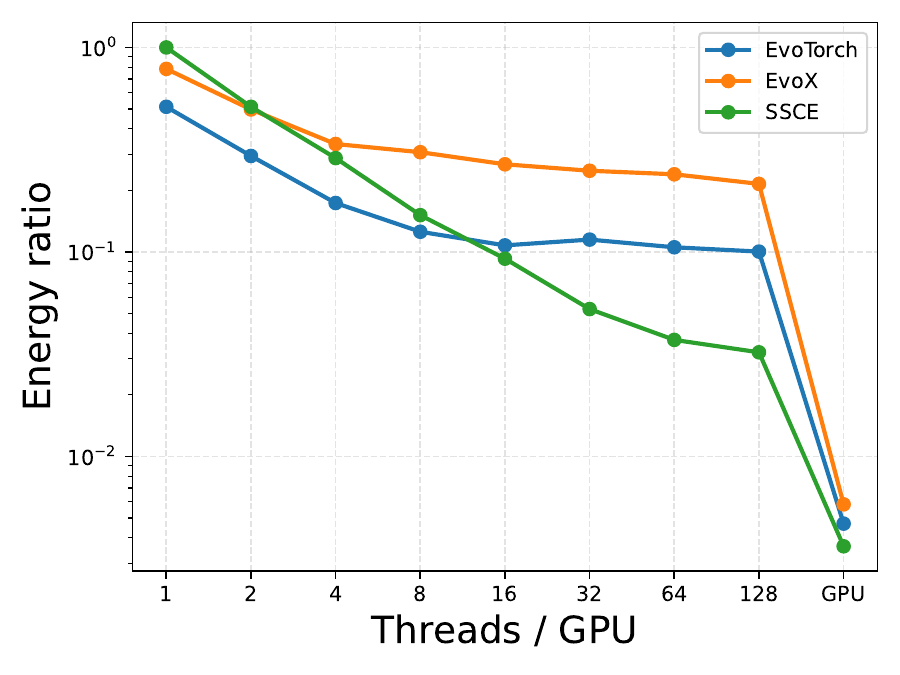}
            \caption{Energy ratio vs single-threaded SSCE}
            \label{fig:cuda::DE::energy}
        \end{subfigure}
        \caption{Comparison of the proposed model with the related models EvoX and EvoTorch
        for the DE$^{*}_{1280}$ algorithm on the Weierstrass function ($D=2000$) under the
        fixed-target approach with a target objective value of 1000. Results are averaged over 25
        independent runs on a single VEGA node using from 1 to 128 CPU threads and 1 GPU.}
        \label{fig:cuda::DE::comparison} 
    \end{figure*}

    The proposed SSCE framework was compared with the EvoX (version 1.3.0)~\citep{huang25} and
    EvoTorch (version 0.6.1)~\citep{toklu23} frameworks using the DE$^{*}_{1280}$ algorithm on the
    Weierstrass function ($D=2000$) under a fixed-target approach with a target objective value of
    1000. The results are presented in Fig.~\ref{fig:cuda::DE::comparison}. The mean runtime
    required to reach the target objective value shows that the proposed model exhibits the longest
    runtime (Fig.~\ref{fig:cuda::DE::runtime}), the lowest evaluation throughput
    (Fig.~\ref{fig:cuda::DE::speed}), and the highest energy consumption
    (Fig.~\ref{fig:cuda::DE::energy}) in the single-threaded runs. However, its performance improves
    substantially as the number of threads increases. When using 128 threads, the proposed model
    achieves the shortest runtime, the highest evaluation throughput, and the lowest energy
    consumption among the compared frameworks. The proposed model also demonstrates the best
    performance in the single-GPU setup when using the configuration identified in
    Table~\ref{tab:best_configs}. On average, it requires only 7.6\,s to reach the target objective
    value, whereas EvoX and EvoTorch require 8.7\,s and 8.6\,s, respectively. Furthermore, the
    proposed model achieves the highest evaluation throughput of 551,152 evaluations per second,
    compared with 489,659 and 496,285 evaluations per second for EvoX and EvoTorch, respectively.
    Using four GPUs for SSCE further improves performance, reducing the runtime to 6.23\,s and
    increasing the evaluation throughput to 677,754 evaluations per second.

    \subsubsection{Key Findings}
    From the results presented in this section, we can conclude that the proposed parallel solvers
    effectively exploit the available CPU resources to increase evaluation throughput, improve
    solution quality under a fixed-budget approach, and substantially reduce runtime and energy
    consumption under a fixed-target approach. Furthermore, the distributed execution model provides
    additional performance gains through the concurrent utilization of multiple nodes and the
    exchange of information among them.

    Across different problem dimensions, the proposed parallelization model demonstrates increasing
    speedups as the problem dimension grows. Higher-dimensional problems require more computational
    effort per function evaluation, resulting in a larger parallel fraction of the program and more
    effective utilization of the available CPU resources. Nevertheless, the proposed computational
    model is also beneficial for low-dimensional problems, where it still provides measurable
    performance improvements. By leveraging the hybrid CPU--GPU execution model, it achieves
    substantial reductions in runtime and energy consumption while increasing evaluation throughput
    compared with CPU-only execution.

    The proposed model also demonstrates performance comparable to that of the related frameworks
    EvoX and EvoTorch in our experiment. Although it exhibits the longest runtime, the lowest
    evaluation throughput, and the highest energy consumption in single-threaded executions, its
    performance improves substantially as the number of threads increases. This demonstrates that
    the proposed computational model scales more effectively on CPU resources. The results also
    suggest that the proposed model exhibits favorable GPU resource utilization compared with the
    considered reference frameworks within the context of the experiment.
    
    By analyzing jDE$_{384}$ and jDE$_{1280}$, we can also conclude that population size influences
    the achievable speedup. Larger populations increase the computational workload and,
    consequently, improve the utilization of parallel resources. However, they also tend to slow
    convergence, which may reduce overall optimization efficiency. Therefore, the population size
    should be chosen carefully to balance parallel efficiency and convergence speed.

    We can also observe that the evaluation throughput of L-SHADE is lower than that of
    jDE$_{1280}$. In L-SHADE, the entire population must be evaluated before population size
    reduction can be performed, introducing additional synchronization overhead. Furthermore, the
    population size reduction is executed by a single thread, which may explain the following: the
    evaluation throughput of jDE$_{1280}$ is higher than that of L-SHADE, the average run power of
    L-SHADE is lower than that of jDE, and the speedup of jDE$_{1280}$ is higher than that of
    L-SHADE.

    \subsection{Run-level parallelization performance}
    \label{subsec:parallel-runs2}

    \begin{figure*}[pos=t!]
        \centering
        \begin{subfigure}[b]{0.32\textwidth}
            \centering
            \includegraphics[width=\linewidth]
            {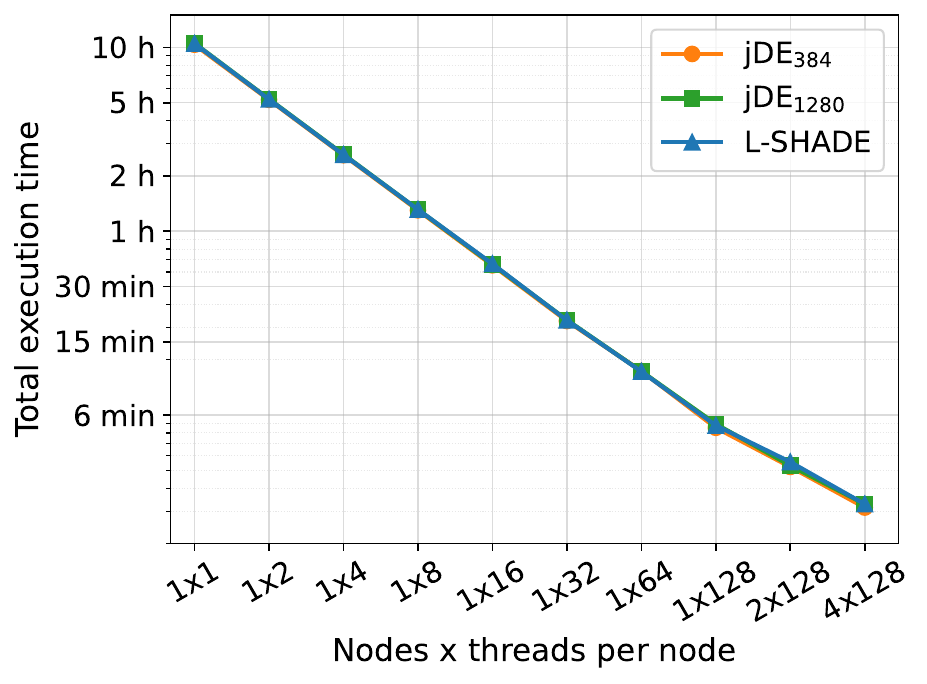}
            \caption{Total execution time}
            \label{fig:runs:cec17:total_runtime}
        \end{subfigure}
        \hfill
        \begin{subfigure}[b]{0.32\textwidth}
            \centering
            \includegraphics[width=\linewidth]
            {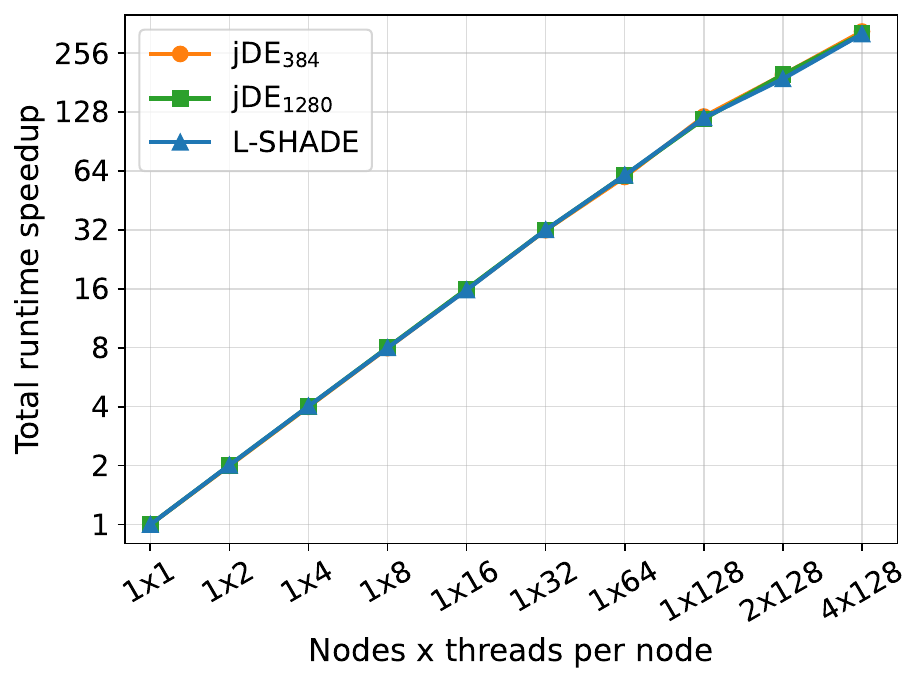}
            \caption{Speedup relative to one thread}
            \label{fig:runs:cec17:runtime_speedup} 
        \end{subfigure}
        \hfill
         \begin{subfigure}[b]{0.32\textwidth}
            \centering
            \includegraphics[width=\linewidth]
            {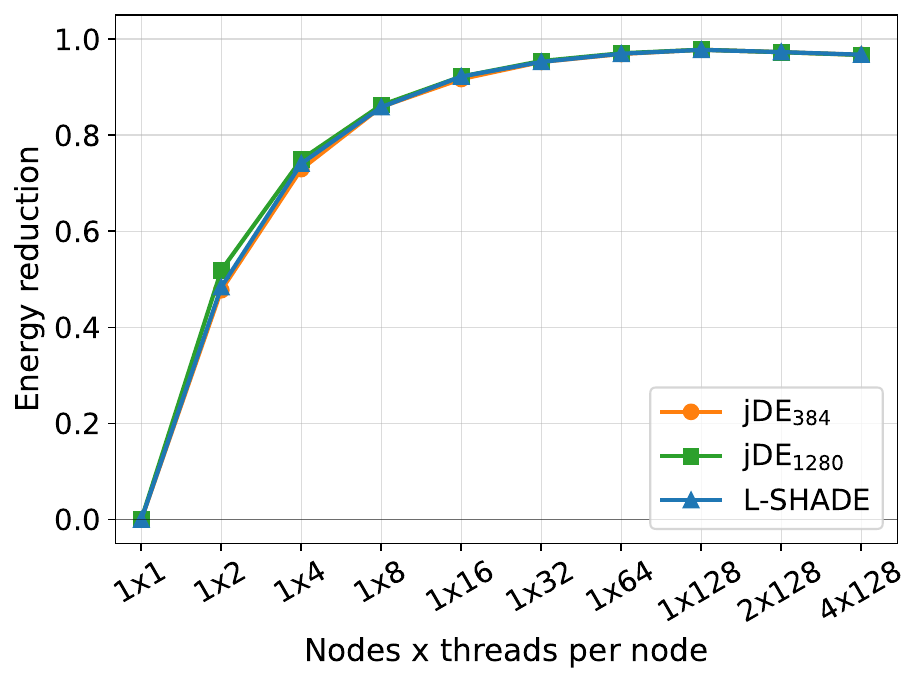}
            \caption{Energy reduction}
            \label{fig:runs:cec17:energy_reduction}
        \end{subfigure}
        \caption{Performance comparison of benchmarking on the CEC'17 benchmark suite.}
        \label{fig:runs:cec17}
    \end{figure*}

    The computational model for parallel runs was evaluated using the CEC'17 benchmark suite. The
    results for single-threaded algorithms executed on a single node are presented in
    Fig.~\ref{fig:runs:cec17}. The total execution time includes the time required to complete all
    optimization runs across all benchmark functions. As shown in
    Fig.~\ref{fig:runs:cec17:total_runtime}, the total execution time decreases as the number of
    concurrent runs (threads) increases, achieving a speedup of approximately 120. This trend
    continues when distributed execution is employed on two and four nodes, each running 128
    concurrent runs, increasing the speedup to approximately 320. Consequently, the total execution
    time is reduced from approximately 10\,h for single-run execution to about 2\,min when using
    four nodes, each with 128 concurrent runs.

    The corresponding energy reduction is shown in Fig.~\ref{fig:runs:cec17:energy_reduction}.
    Compared with single-run execution, energy consumption is reduced by 0.978 when using 128
    concurrent runs on a single node. Although distributed execution on four nodes further decreases
    the total execution time, it does not provide additional energy savings compared with the
    single-node configuration using 128 concurrent runs, as more computational resources are
    utilized simultaneously.

    These results demonstrate that the proposed computational model for parallel runs effectively
    exploits available CPU resources, substantially reducing the total execution time required for
    multiple runs and also improving benchmarking efficiency. Furthermore, distributed execution
    enables further runtime reductions by concurrently utilizing multiple computing nodes. These
    characteristics make the proposed model particularly suitable for computationally intensive
    problems and benchmarking scenarios. Consequently, the time and energy required for developing,
    evaluating, comparing, and applying stochastic optimization algorithms can be significantly
    reduced.

    \section{Conclusion}
    \label{sec:conclusion}
    This paper presents an environment for the development, benchmarking, and application of
    stochastic optimization algorithms for solving optimization problems by leveraging parallel
    computing. The proposed environment provides a unified programming interface for developing
    optimization algorithms, while its modular architecture facilitates the integration of new
    algorithms and optimization problems. The underlying computational model supports
    single-threaded, multi-threaded, and distributed execution across multiple computing nodes.
    Multi-threaded execution enables algorithm-level parallelism through CPU threads, while
    candidate solutions can be evaluated concurrently on either CPU or GPU resources. When GPUs are
    utilized, candidate evaluations are performed asynchronously to improve resource utilization and
    throughput. The environment also supports run-level parallelism, allowing multiple independent
    optimization runs to be executed simultaneously.

    The proposed environment was evaluated using the Weierstrass function and the CEC'17 and CEC'13
    LSGO benchmark suites. The results demonstrate that it effectively exploits available CPU and
    GPU resources to increase evaluation throughput and improve solution quality in fixed-budget
    scenarios, while substantially reducing runtime and energy consumption in fixed-target
    scenarios. Furthermore, the distributed execution model provides additional performance gains
    through the concurrent utilization of multiple computing nodes and information exchange among
    them. Within the scope of the conducted experiments, the proposed environment also demonstrates
    competitive overall performance compared to the related frameworks EvoX and EvoTorch. Although
    it exhibits lower performance in single-threaded execution, its performance improves
    substantially as the number of threads increases, demonstrating good scalability. The results
    further show that the proposed computational model can utilize GPU resources efficiently. In
    addition, the use of multiple GPUs can provide further performance improvements. For example, in
    a fixed-target scenario, single-threaded execution of the simplified differential evolution
    algorithm, taken from EvoX and EvoTorch, requires 4270\,s to reach the target objective value,
    whereas the use of four GPUs and 32 CPU threads reduces the runtime to 6.23\,s, corresponding to
    a speedup of 685.4. The run-level parallelization model was also evaluated using the CEC'17
    benchmark suite. The results demonstrate that the proposed approach effectively exploits
    available CPU resources and distributed computing infrastructure to substantially reduce the
    total benchmarking time. Consequently, the proposed environment is well suited for the rapid
    development, evaluation, comparison, and application of stochastic optimization algorithms for
    solving different optimization problems.

    Future work will focus on extending the proposed environment to support additional optimization
    paradigms, including multi-objective optimization, surrogate-assisted optimization, and
    multimodal optimization. We also plan to develop new optimization algorithms specifically
    designed to exploit the proposed parallelization model more effectively.




    \printcredits

    \section*{Declaration of generative AI and AI-assisted technologies in the manuscript preparation
    process}
    
    {\bf Statement}: During the preparation of this work, the authors used AI to assist with
    language refinement and improve the writing process. After using this tool, the authors
    reviewed and edited the content as needed and take full responsibility for the
    content of the published article.




    \balance
    \bibliographystyle{cas-model2-names}

    \bibliography{paper}

@techreport{cec13lsgo,
  author      = {Li, Xiaodong and Tang, Ke and Omidvar, Mohammad Nabi and Yang, Zhenyu and Qin, Kai},
  title       = {Benchmark Functions for the CEC'2013 Special Session and Competition on Large-Scale Global Optimization},
  institution = {RMIT University, Australia, and University of Birmingham, UK},
  year        = {2013},
  type        = {Technical Report},
  month       = {January},
  note        = {RMIT University, Evolutionary Computation and Machine Learning Group}
}

@techreport{cec17,
  author      = {Awad, N. H. and Ali, M. Z. and Liang, J. J. and Qu, B. Y. and Suganthan, P. N.},
  title       = {{Problem Definitions and Evaluation Criteria for the CEC 2017 Special Session and Competition on Single Objective Real-Parameter Numerical Optimization}},
  institution = {Nanyang Technological University and Jordan University of Science and Technology and Zhengzhou University},
  year        = {2016},
  month       = oct,
  type        = {Technical Report}
}

@techreport{cec19,
  title={{Problem definitions and evaluation criteria for the 100-digit challenge special session and competition on single objective numerical optimization}},
  author={Price, KV and Awad, NH and Ali, MZ and Suganthan, PN},
  year={2018},
}

@article{nikolaus21,
  author={Nikolaus Hansen and Anne Auger and Raymond Ros and Olaf Mersmann and Tea Tušar and Dimo Brockhoff},
  title={{COCO: a platform for comparing continuous optimizers in a black-box setting}},
  journal={Optimization Methods and Software},
  volume={36},
  number={1},
  pages={114--144},
  year= {2021},
  publisher={Taylor \& Francis},
  doi = {10.1080/10556788.2020.1808977},
}

@inproceedings{scott19,
  author={Scott, Eric O. and Luke, Sean},
  title={{ECJ at 20: toward a general metaheuristics toolkit}},
  year={2019},
  isbn={9781450367486},
  publisher={Association for Computing Machinery},
  address={New York, NY, USA},
  doi={10.1145/3319619.3326865},
  booktitle={Proceedings of the Genetic and Evolutionary Computation Conference Companion},
  pages={1391–1398},
  numpages={8},
  location={Prague, Czech Republic},
  series={GECCO '19}
}

@article{Zatarain25,
  author = {Zatarain Salazar, Jazmin and Hadka, David and Reed, Patrick and Seada, Haitham and Deb, Kalyanmoy},
  title = {Diagnostic benchmarking of many-objective evolutionary algorithms for real-world problems},
  journal = {Engineering Optimization},
  volume = {57},
  number = {1},
  pages = {287--308},
  year = {2025},
  publisher = {Taylor \& Francis},
  doi = {10.1080/0305215X.2024.2381818},
}

@article{virtanen20,
  title={{SciPy 1.0: fundamental algorithms for scientific computing in Python}},
  author={Virtanen, Pauli and Gommers, Ralf and Oliphant, Travis E and Haberland, Matt and
          Reddy, Tyler and Cournapeau, David and Burovski, Evgeni and Peterson, Pearu and
          Weckesser, Warren and Bright, Jonathan and others},
  journal={Nature methods},
  volume={17},
  number={3},
  pages={261--272},
  year={2020},
  publisher={Nature Publishing Group US New York},
  doi={10.1038/s41592-019-0686-2}
}

@article{blank20,
  author={Blank, Julian and Deb, Kalyanmoy},
  journal={IEEE Access},
  title={{Pymoo: Multi-Objective Optimization in Python}},
  year={2020},
  volume={8},
  number={},
  pages={89497-89509},
  doi={10.1109/ACCESS.2020.2990567}
}

@article{bruno23,
  title={{Multi-objective optimization of adiabatic styrene reactors using Generalized Differential Evolution 3 (GDE3)}},
  journal={Chemical Engineering Science},
  volume={265},
  pages={118196},
  year={2023},
  issn={0009-2509},
  doi={10.1016/j.ces.2022.118196},
  author={Bruno Leite and Andréa Oliveira Souza da Costa and Esly Ferreira da {Costa Junior}},
}

@article{huang25,
  author={Huang, Beichen and Cheng, Ran and Li, Zhuozhao and Jin, Yaochu and Tan, Kay Chen},
  journal={IEEE Transactions on Evolutionary Computation},
  title={{EvoX: A Distributed GPU-Accelerated Framework for Scalable Evolutionary Computation}},
  year={2025},
  volume={29},
  number={5},
  pages={1649-1662},
  doi={10.1109/TEVC.2024.3388550}
}

@misc{toklu23,
  title={{EvoTorch: Scalable Evolutionary Computation in Python}},
  author={Nihat Engin Toklu and Timothy Atkinson and Vojtěch Micka and Paweł Liskowski and Rupesh Kumar Srivastava},
  year={2023},
  eprint={2302.12600},
  archivePrefix={arXiv},
  primaryClass={cs.NE},
  url={https://arxiv.org/abs/2302.12600},
}

@inproceedings{Dreo21,
  author={Dreo, Johann and Liefooghe, Arnaud and Verel, S\'{e}bastien and Schoenauer, Marc and Merelo, Juan J. and Quemy, Alexandre and Bouvier, Benjamin and Gmys, Jan},
  title={{Paradiseo: from a modular framework for evolutionary computation to the automated design of metaheuristics: 22 years of Paradiseo}},
  year={2021},
  isbn={9781450383516},
  publisher={Association for Computing Machinery},
  address={New York, NY, USA},
  doi={10.1145/3449726.3463276},
  booktitle={Proceedings of the Genetic and Evolutionary Computation Conference Companion},
  pages={1522–1530},
  numpages={9},
  location={Lille, France},
  series={GECCO '21}
}

@article{biscani20,
  doi={10.21105/joss.02338},
  year={2020},
  publisher={The Open Journal},
  volume={5},
  number={53},
  pages={2338},
  author={Biscani, Francesco and Izzo, Dario},
  title={{A parallel global multiobjective framework for optimization: pagmo}},
  journal={Journal of Open Source Software}
}

@inproceedings{coelho11,
  title={{OptFrame: a computational framework for combinatorial optimization problems}},
  author={Coelho, Igor Machado and Munhoz, Pablo Luiz Araujo and Haddad, Matheus Nohra and Coelho, Vitor Nazario and de Melo Silva, Marcos and Souza, Marcone Jamilson Freitas and Ochi, Luiz Satoru},
  booktitle={Agra, Agostinho and Doostmohammadi, Mahdi (2011) A Polyhedral Study of Mixed 0-1 Set. In: Proceedings of the 7th ALIO/EURO Workshop. ALIO-EURO 2011, Porto, pp. 57-59.},
  pages={51},
  year={2011}
}

@article{coelho20,
  title={{Microbenchmark Studies in OptFrame: a 10-Year Anniversary}},
  author={Coelho, Igor M and Coelho, Vitor N and Zudio, Anderson and Ara{\'u}jo, Rodolfo and Haddad, Matheus N and Munhoz, Pablo Luiz A and Maia, Breno SM and Ochi, Luiz Satoru and Souza, MJF},
  journal={Simp{\'o}sio Brasileiro de Pesquisa Operacional},
  pages={1--12},
  address={Jo{\~a}o Pessoa},
  year={2020}
}

@inproceedings{mouret10,
  author={Mouret, Jean-Baptiste and Doncieux, Stéphane},
  booktitle={IEEE Congress on Evolutionary Computation},
  title={{Sferesv2: Evolvin' in the multi-core world}},
  year={2010},
  volume={},
  number={},
  pages={1-8},
  doi={10.1109/CEC.2010.5586158}
}

@article{jakobovic24,
  title={{ECF: A C++ framework for evolutionary computation}},
  journal={SoftwareX},
  volume={27},
  pages={101640},
  year={2024},
  issn={2352-7110},
  doi={10.1016/j.softx.2024.101640},
  author={Domagoj Jakobovic and Marko Đurasević and Stjepan Picek and Bruno Gašperov},
}

@article{tomczyk25,
  title={{JECDM: A Java framework for Evolutionary Computation and Decision-Making}},
  journal={SoftwareX},
  volume={32},
  pages={102394},
  year={2025},
  issn={2352-7110},
  doi={10.1016/j.softx.2025.102394},
  author={Michał K. Tomczyk and Miłosz Kadziński},
}

@article{storn97,
  author={R. Storn and K. Price},
  title={{Differential Evolution - A Simple and Efficient Heuristic for Global Optimization Over Continuous Spaces}},
  journal={{J. Glob. Optim.}},
  year={1997},
  volume={11},
  number={4},
  pages={341--359},
  publisher={{Kluwer Academic Publishers}},
}

@techreport{storn95,
  author={R. Storn and K. Price},
  title={{Differential Evolution - a simple and efficient adaptive scheme for global optimization over continuous spaces}},
  number={TR-95-012},
  NOaddress={Berkeley, CA},
  year={1995},
  institution={Berkeley, CA},
}

@Article{brest06,
  author={J.~Brest and S.~Greiner and B.~Bo\v{s}kovi\'{c} and M.~Mernik and V.~\v{Z}umer},
  title={{Self-Adapting Control Parameters in Differential Evolution: A Comparative Study on Numerical Benchmark Problems}},
  journal={{IEEE} Trans. Evol. Comput},
  year={2006},
  volume={10},
  number={6},
  pages={646--657},
  doi={10.1109/TEVC.2006.872133}
}

@inproceedings{tanabe14,
  title={{Improving the search performance of SHADE using linear population size reduction}},
  author={Tanabe, R. and Fukunaga, A.S.},
  booktitle={2014 IEEE Congress on Evolutionary Computation (CEC2014)},
  pages={1658--1665},
  year={2014},
  organization={IEEE}
}

@misc{vega26,
  author       = {{Institute of Information Science (IZUM)}},
  title        = {Vega Supercomputer},
  year         = {2026},
  howpublished = {\url{https://izum.si/en/vega-en/}},
  note         = {Accessed: 2026-9-28}
}

@article{wang13,
  title = {{Parallel differential evolution with self-adapting control parameters and generalized opposition-based learning for solving high-dimensional optimization problems}},
  journal = {Journal of Parallel and Distributed Computing},
  volume = {73},
  number = {1},
  pages = {62-73},
  year = {2013},
  note = {Metaheuristics on GPUs},
  issn = {0743-7315},
  doi = {10.1016/j.jpdc.2012.02.019},
  author = {Hui Wang and Shahryar Rahnamayan and Zhijian Wu},
}

@article{Casella18,
  title = {{Exploiting multi-core and GPU hardware to speed up the registration of range images by means of Differential Evolution}},
  journal = {Journal of Parallel and Distributed Computing},
  volume = {133},
  pages = {307-318},
  year = {2019},
  issn = {0743-7315},
  doi = {10.1016/j.jpdc.2018.07.002},
  author = {A. Casella and I. {De Falco} and A. {Della Cioppa} and U. Scafuri and E. Tarantino},
}

@article{Ha22,
  title = {{A parallel differential evolution with cooperative multi-search strategy for sizing truss optimization}},
  journal = {Applied Soft Computing},
  volume = {131},
  pages = {109762},
  year = {2022},
  issn = {1568-4946},
  doi = {10.1016/j.asoc.2022.109762},
  author = {The-Viet Ha and Quoc-Hung Nguyen and Tan-Tien Nguyen},
}

@article{Talbi19,
  title = {A unified view of parallel multi-objective evolutionary algorithms},
  journal = {Journal of Parallel and Distributed Computing},
  volume = {133},
  pages = {349-358},
  year = {2019},
  issn = {0743-7315},
  doi = {10.1016/j.jpdc.2018.04.012},
  author = {El-Ghazali Talbi},
}

@article{Li23, 
  author={Li, Jian-Yu and Du, Ke-Jing and Zhan, Zhi-Hui and Wang, Hua and Zhang, Jun}, 
  journal={{IEEE Transactions on Cybernetics}},
  title={{Distributed Differential Evolution With Adaptive Resource Allocation}}, 
  year={2023}, 
  volume={53}, 
  number={5}, 
  pages={2791-2804}, 
  doi={10.1109/TCYB.2022.3153964}
}

@article{DAS16,
  title = {Recent advances in differential evolution – An updated survey},
  journal = {Swarm and Evolutionary Computation},
  volume = {27},
  pages = {1-30},
  year = {2016},
  issn = {2210-6502},
  doi = {10.1016/j.swevo.2016.01.004},
  author = {Swagatam Das and Sankha Subhra Mullick and P.N. Suganthan},
}

    \end{document}